\documentclass[journal]{IEEEtran}

\usepackage{amsmath}
\usepackage{bm}
\usepackage{amssymb}

\usepackage{graphicx}
\usepackage{booktabs}
\usepackage{array}
\usepackage{tabularx}
\usepackage{float}

\usepackage{xcolor}
\usepackage{textcomp}
\usepackage{url}

\usepackage{tikz}
\usetikzlibrary{
    arrows.meta,
    positioning,
    shapes.geometric,
    fit,
    backgrounds,
    calc
}
\usepackage{fontawesome5}

\usepackage{algorithm}
\usepackage{algpseudocode}
    
\usepackage{hyperref}
\usepackage{url}

\def\BibTeX{{\rm B\kern-.05em{\sc i\kern-.025em b}\kern-.08em
    T\kern-.1667em\lower.7ex\hbox{E}\kern-.125emX}}

\AtBeginDocument{
    \definecolor{ojcolor}{cmyk}{0.93,0.59,0.15,0.02}
}

\begin{document}


\title{LLM-Assisted Resource-Aware Online AutoML for IoT Intrusion Detection}

\author{
\IEEEauthorblockN{
Fatemeh Dehrouyeh\IEEEauthorrefmark{1},
Li Yang\IEEEauthorrefmark{1}\IEEEauthorrefmark{2},
and Abdallah Shami\IEEEauthorrefmark{1}
}

\IEEEauthorblockA{
\IEEEauthorrefmark{1}Department of Electrical and Computer Engineering,\\
Western University, London, ON N6A 3K7, Canada
}

\IEEEauthorblockA{
\IEEEauthorrefmark{2}Faculty of Business and Information Technology,\\
Ontario Tech University, Oshawa, ON L1G 0C5, Canada
}

\IEEEauthorblockA{
Emails: fdehrouy@uwo.ca, liyang@ontariotechu.ca, abdallah.shami@uwo.ca
}
}

\maketitle







\begin{abstract}
Internet of Things (IoT) intrusion detection systems (IDS) must detect evolving attacks in real time while operating under strict latency and memory constraints at edge nodes and gateways. Online learning supports incremental model updating for streaming traffic, but designing an effective resource-aware online intrusion detection workflow still requires substantial expert effort, including feature selection, model selection, hyperparameter optimization, and multi-objective evaluation. This paper proposes a Large Language Model (LLM)-assisted resource-aware online Automated Machine Learning (AutoML) workflow for IoT intrusion detection. The proposed approach uses an LLM to generate workflow components while keeping raw traffic data, script execution, and experimental validation within the local environment. The workflow consists of three stages: data and feature engineering from structured dataset profiles, online model selection and hyperparameter optimization, and Pareto-based candidate-configuration evaluation. Candidate configurations are evaluated using a prequential test-then-train protocol and ranked by maximizing macro-F1 score while minimizing runtime per sample and model size. Experimental evaluations on ToN-IoT and CICIDS2017 demonstrate that the LLM-assisted workflow achieves competitive, resource-efficient IDS configurations while exploring a substantially smaller search space than the expert-designed baseline. On ToN-IoT, the best LLM-generated configuration, an Adaptive Random Forest model, achieves a macro-F1 score of 0.9869, a runtime of 0.0835 ms per sample, and a model size of 2.5329 MB. Compared with the strongest expert-designed configuration, it improves detection performance while substantially reducing runtime and memory usage. The additional CICIDS2017 evaluation demonstrates a similar pattern, supporting the generalizability of the proposed workflow across different intrusion-detection datasets.
\end{abstract}


\maketitle

\section{Introduction}

The widespread adoption of IoT systems increases the complexity of interactions among connected devices and generates large volumes of network traffic, thereby expanding the opportunities available to cyber adversaries. As a result, detecting and mitigating cyberattacks against IoT systems has become a critical cybersecurity priority~\cite{INUWA2024101162}. The streaming behavior of IoT devices makes intrusion detection challenging, particularly when monitoring is performed at edge nodes or IoT gateways, where detection must be performed in real time under limited processing and memory resources~\cite{reis2025scalable}. In such deployments, detection models must not only identify attacks accurately, but also operate with low latency and limited memory.

Online learning algorithms provide an effective solution for lightweight and real-time intrusion detection in resource-constrained IoT edge and gateway environments because they update detection models incrementally as streaming traffic arrives, reducing the need for repeated offline retraining and supporting adaptation to evolving network behavior~\cite{wahab2022intrusion}. This motivation is further supported by Nakip and Gelenbe~\cite{nakip2024online}, who showed that a fully online self-supervised IDS can adapt to time-varying network traffic without prior offline learning or offline data collection, while achieving slightly higher accuracy than an offline-trained Multilayer Perceptron (MLP) model for malicious traffic detection.
However, selecting an effective online intrusion detection configuration remains difficult because feature selection, model choice, hyperparameter settings, predictive performance, runtime, and model size must be considered jointly~\cite{dehrouyeh2026resource}.

One way to reduce this design complexity is to use AutoML. AutoML refers to the automation of machine-learning pipeline design, including data preprocessing, feature selection, model selection, hyperparameter optimization, and model evaluation~\cite{yang2025toward}. In intrusion detection, AutoML can reduce expert-driven trial-and-error by systematically exploring candidate feature subsets, learning algorithms, and hyperparameter configurations. In the online IoT IDS setting considered in this work, AutoML must search over learning models that support incremental updates from streaming traffic, while also considering detection latency and memory usage for edge and gateway deployment. However, designing an effective resource-aware online AutoML workflow still requires substantial expert effort to define preprocessing strategies, feature subsets, online model families, hyperparameter search spaces, streaming evaluation protocols, and configuration selection criteria~\cite{celik2023online, neutatz2024automl}.

Although a recent study has explored multi-objective AutoML for designing resource-aware online IoT IDS models~\cite{dehrouyeh2026resource}, constructing such a pipeline still requires considerable expert effort. 
Recent progress in LLMs provides an opportunity to reduce this manual design burden by assisting with the generation and organization of machine-learning workflows~\cite{gu2025large}. 
LLMs are generative AI models based on deep neural networks that learn patterns from large-scale training corpora and generate human-like natural-language or code outputs in response to prompts~\cite{gupta2023chatgpt}.
In machine-learning workflow design, an LLM can assist by translating high-level task requirements into concrete preprocessing steps, model-search scripts, evaluation logic, and structured outputs. In this work, the LLM is not used as a detection model and does not directly access raw traffic records. Instead, it acts as a workflow-generation assistant that receives structured dataset summaries and task-specific prompts, then generates scripts that are executed and validated locally.

Gu \textit{et al.}~\cite{gu2025large} recently reviewed the role of LLMs in constructing and optimizing machine-learning workflows. They identify three main stages in ML workflow development: data and feature engineering, model selection and hyperparameter optimization, and candidate-configuration evaluation. They also emphasize that manually constructing such workflows requires substantial machine-learning expertise, domain knowledge, and engineering effort.

\begin{figure*}[t]
\centering
\resizebox{0.96\textwidth}{!}{%
\begin{tikzpicture}[
    font=\sffamily,
    >=Latex,
    line width=0.8pt,
    device/.style={
        draw=cyan!65!blue,
        fill=cyan!6,
        rounded corners=3pt,
        minimum width=2.05cm,
        minimum height=0.70cm,
        align=center,
        font=\small
    },
    gatewaystyle/.style={
        draw=teal!75!black,
        fill=teal!8,
        rounded corners=4pt,
        minimum width=3.35cm,
        minimum height=1.38cm,
        align=center,
        font=\small
    },
    offlinebox/.style={
        draw=cyan!65!blue,
        fill=cyan!6,
        rounded corners=4pt,
        minimum width=3.35cm,
        minimum height=1.22cm,
        align=center,
        font=\small
    },
    outputbox/.style={
        draw=gray!65,
        fill=gray!6,
        rounded corners=3pt,
        minimum width=2.65cm,
        minimum height=0.73cm,
        align=center,
        font=\small
    },
    flow/.style={
        -{Latex[length=2mm]},
        draw=black!60,
        line width=0.85pt
    },
    designflow/.style={
        -{Latex[length=2mm]},
        draw=teal!70!black,
        dashed,
        line width=0.9pt
    },
    smalllabel/.style={
        font=\tiny,
        inner sep=0pt,
        text=black!75
    }
]


\node[anchor=west,font=\bfseries\small]
    at (0,3.50)
    {Online IoT Environment};

\node[device] (sensor) at (1.2,2.65)
    {\faThermometerHalf\quad Sensor};

\node[device] (camera) at (1.2,1.75)
    {\faVideo\quad Camera};

\node[device] (device1) at (1.2,0.85)
    {\faMicrochip\quad Device};

\coordinate (hub) at (3.55,1.75);

\draw[black!60]
    (sensor.east) -- (3.25,2.65)
    -- (3.25,1.75);

\draw[black!60]
    (camera.east) -- (hub);

\draw[black!60]
    (device1.east) -- (3.25,0.85)
    -- (3.25,1.75);

\node[gatewaystyle] (gateway) at (7.0,1.75)
{
    \faShield*\quad\textbf{Edge Gateway}\\[4pt]
    Online IDS\\
    Incremental Updating
};

\draw[flow]
    (hub) --
    node[midway,above=2pt,smalllabel]
    {Network Traffic}
    (gateway.west);

\node[outputbox] (normal) at (12.2,2.55)
{
    \faCheckCircle\quad Normal Traffic
};

\node[
    outputbox,
    draw=orange!80!black,
    fill=orange!8
] (attack) at (12.2,0.95)
{
    \faExclamationTriangle\quad Attack Alert
};

\coordinate (split) at (10.15,1.75);

\draw[black!60]
    (gateway.east) -- (split);

\draw[flow]
    (split) |- (normal.west);

\draw[flow]
    (split) |- (attack.west);


\draw[
    densely dashed,
    gray!45,
    line width=0.65pt
]
    (0,0.12) -- (14,0.12);


\node[anchor=west,font=\bfseries\small]
    at (0,-0.30)
    {Offline LLM-Assisted Workflow Design};

\node[offlinebox] (profile) at (1.85,-1.65)
{
    \faDatabase\quad\textbf{Dataset Profile}\\[4pt]
    Local Feature Statistics
};

\node[
    offlinebox,
    draw=teal!75!black,
    fill=teal!8
] (llm) at (7.0,-1.65)
{
    \faRobot\quad\textbf{LLM Assistant}\\[4pt]
    AutoML Design
};

\node[offlinebox] (config) at (12.15,-1.65)
{
    \faCog\quad\textbf{IDS Configuration}\\[4pt]
    Locally Evaluated
};

\draw[designflow]
    (profile.east) --
    node[midway,above=2pt,smalllabel]
    {Structured Profile}
    (llm.west);

\draw[designflow]
    (llm.east) --
    node[midway,above=2pt,smalllabel]
    {Workflow Code}
    (config.west);


\draw[
    -{Latex[length=2mm]},
    draw=teal!75!black,
    line width=0.95pt
]
    (config.north)
    -- (12.15,-0.85)
    -- (9.45,-0.85)
    -- (9.45,0.42)
    -- (7.0,0.42)
    -- (gateway.south);

\node[
    smalllabel,
    text=teal!70!black,
    anchor=south
]
    at (8.0,0.46)
    {Configuration Deployment};


\node[
    draw=gray!30,
    fill=gray!5,
    rounded corners=3pt,
    minimum width=10.4cm,
    minimum height=0.52cm,
    align=center,
    font=\scriptsize
] at (7.0,-2.75)
{
    \textbf{Optimization Objectives:}
    \quad $\uparrow$ Macro F1
    \qquad $\downarrow$ Prediction Latency
    \qquad $\downarrow$ Model Size
};

\end{tikzpicture}%
}

\caption{
Application-oriented illustration of the proposed
LLM-assisted resource-aware online AutoML approach
for IoT intrusion detection.
}

\label{fig:iot_application}
\end{figure*}
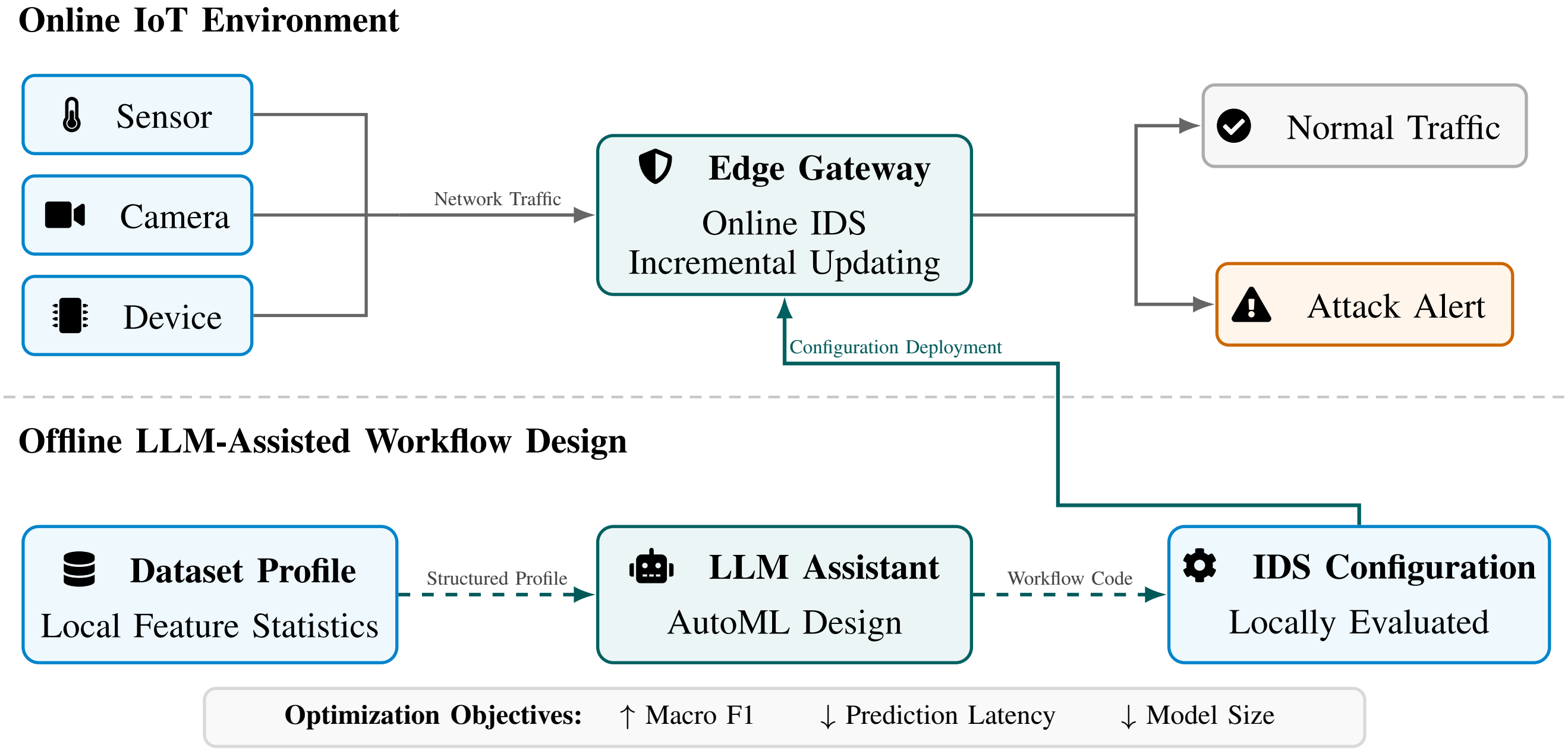

Figure~\ref{fig:iot_application} illustrates the
application of the proposed LLM-assisted resource-aware
online AutoML approach in an IoT environment, showing
how the LLM supports offline workflow design while the
selected IDS configuration is intended to perform online
intrusion detection at the edge gateway.

Despite recent progress in online intrusion detection, AutoML, and LLM-assisted machine-learning workflows, there remains a practical gap in developing resource-aware and deployment-oriented IDS solutions that support incremental learning in IoT environments.
Existing LLM-assisted AutoML approaches mainly focus on general machine-learning workflow automation. They do not explicitly target the requirements of online IoT intrusion detection, where the goal is not only to generate code but to identify deployable IDS configurations under streaming and resource-constrained conditions. This work addresses this gap by using an LLM as a workflow-design assistant for resource-aware online IoT intrusion detection. Specifically, the LLM is used to generate and organize executable workflow components for data and feature engineering, online model selection and hyperparameter optimization, and Pareto-based multi-objective evaluation, while the raw traffic data and experimental execution remain within the local environment.

More specifically, in this work, the LLM assistant is used as a workflow-designer that receives structured dataset profiles, intermediate files, and task-specific prompts, and uses them to generate executable scripts and standardized outputs for data and feature engineering, online model selection and hyperparameter optimization, and Pareto-based candidate-configuration evaluation. Candidate online models are evaluated using a prequential test-then-train protocol, and the final configurations are selected by maximizing macro F1 score while minimizing runtime per sample and model size. Macro F1 score is used as the primary predictive objective because it balances precision and recall within each class, gives equal importance to the normal and attack classes, and is less affected by class imbalance than accuracy. 
The objective is to examine whether executing an LLM-assisted workflow can yield competitive and interpretable resource-aware online IDS configurations while reducing manual workflow-design effort.

The main contributions of this paper are as follows:
\begin{itemize}
\item We formulate LLM-assisted online IoT intrusion detection as a deployment-oriented workflow-design problem, where the goal is to identify resource-aware incremental IDS configurations under streaming traffic, latency, and memory constraints.
\item The LLM-assisted workflow uses the LLM as a workflow-design assistant while keeping raw traffic data access, script execution, and experimental validation within the local environment.
\item We design a three-stage LLM-assisted process for online IDS development. The first stage generates data and feature engineering recommendations from structured dataset profiles, the second stage generates the online model selection and hyperparameter optimization script, and the third stage generates the Pareto-based candidate-configuration evaluation script.
\item We execute the LLM-assisted workflow using online tree-based and tree-ensemble classifiers under a prequential test-then-train protocol, where candidate IDS configurations are assessed using macro F1 score, runtime per sample, and model size.
\item We compare the LLM-assisted workflow with an expert-designed reference workflow on ToN-IoT and CICIDS2017 to evaluate detection performance, resource efficiency, and generalizability while reducing manual workflow-design effort.
\item We provide the generated code, experimental scripts, and LLM prompts through a public GitHub repository\footnote{\url{https://github.com/Western-OC2-Lab/LLM-Online-AutoML-IoT-IDS}} to support transparency and reproducibility.
\end{itemize}

The remainder of this paper is organized as follows. Section~II reviews related work on online IoT intrusion detection, resource-aware AutoML, and LLM-assisted machine-learning workflow design. Section~III presents the proposed LLM-assisted resource-aware online AutoML workflow, including data and feature engineering, online model selection and hyperparameter optimization, and Pareto-based candidate-configuration evaluation. Section~IV describes the experimental setup, including the LLM interactions, dataset and implementation details, the LLM-generated and expert-designed workflow configurations, and the ablation-study design. Section~V presents and discusses the experimental results, including the workflow comparison, ablation study, stability analysis, and generalization evaluation. Finally, Section~VI concludes the paper and summarizes the main findings.

\section{Literature Review}

Online intrusion detection methods have been studied to address the limitations of static IDS models in dynamic IoT environments. Online learning allows an IDS to continuously learn from evolving traffic. However, it also introduces several challenges, including changing traffic distributions, class imbalance, limited label availability, and strict runtime and memory constraints. Among these challenges, concept drift is particularly important. Concept drift occurs when the statistical distribution of network traffic or the relationship between traffic features and class labels changes over time. In IoT intrusion detection, such changes may result from the introduction of new devices, changes in device behavior, network reconfiguration, evolving services, or new attack strategies. Consequently, patterns learned from earlier traffic may become outdated, leading to increased false alarms and reduced detection of emerging attacks. Addressing concept drift is therefore essential for maintaining reliable IDS performance over long-running and continuously evolving traffic streams~\cite{abdullahi2025systematic}.

Wahab~\cite{wahab2022intrusion} proposed an online deep-learning IDS for IoT traffic under data and concept drift, showing that incremental model adaptation can help preserve detection performance as traffic distributions change over time. Similarly, Agbedanu \textit{et al.}~\cite{agbedanu2025almanet} proposed a hybrid online learning IDS for real-time IoT security, where a lightweight margin-based online classifier is combined with an incremental neural network, showing that online updating can support real-time adaptation to evolving IoT traffic while maintaining low memory usage for resource-constrained edge environments.
These studies demonstrate the value of online IDS design for evolving environments.
However, they mainly focus on specific online learning frameworks or model architectures, rather than automating the full IDS development pipeline.

On the other hand, Yang and Shami~\cite{yang2025toward} proposed a multi-objective AutoML-based IDS framework that automates key stages of the machine-learning pipeline, including feature selection, model selection, and hyperparameter optimization. Their framework focuses on selecting efficient IDS configurations by balancing detection performance with computational efficiency. However, the framework is designed for offline IDS model selection under fixed evaluation settings and does not address online intrusion detection, where models must update incrementally as streaming traffic arrives.
This direction was further extended by Dehrouyeh \textit{et al.}~\cite{dehrouyeh2026resource}, who developed a resource-aware online AutoML framework for IoT intrusion detection.  
Although this work addresses the online IDS setting, the workflow still relies on expert-defined design choices.
Therefore, the manual effort required to construct the online AutoML pipeline remains a key limitation.

To reduce the expert effort required to design such online AutoML workflows, LLM-assisted workflow design provides a promising direction. In this context, LLMs can assist in constructing machine-learning workflows.
Unlike conventional AutoML tools that typically rely on predefined search spaces and manually configured workflow components~\cite{yang2025toward}, LLM-assisted approaches can interpret task descriptions, reason over dataset summaries, generate executable code, and organize workflow stages through natural-language interaction.
In this direction, recent work has shown that LLMs can support several stages of machine-learning workflow development, including data and feature engineering, model selection and hyperparameter optimization, and model evaluation and selection~\cite{gu2025large}.
Similarly, LLM-based AutoML agents have been proposed to automate integrated workflows involving data loading, preprocessing, task inference, model construction, hyperparameter optimization, training, and evaluation~\cite{huang2025human}. These studies indicate that LLMs can serve as workflow-design assistants that reduce manual effort in machine-learning workflow development.
In another study, Trirat \textit{et al.}~\cite{trirat2025automl} proposed AutoML-Agent, a multi-agent LLM framework for full-pipeline AutoML that automates the machine-learning development process from a user’s natural-language task description to a deployable model. The framework consists of several specialized agents. An Agent Manager coordinates the overall workflow, a Prompt Agent parses the user request into a structured JSON format, a Data Agent handles data retrieval, preprocessing, and analysis, a Model Agent performs model search, hyperparameter optimization, profiling, and ranking, and an Operation Agent generates the final executable code.

Recent research has explored Transformer- and LLM-based approaches for intrusion detection in computer networks and IoT environments~\cite{KHEDDAR2025103347}, including the use of LLMs as standalone classifiers for network traffic~\cite{mehavilla2026evaluating}. LLMs have also been applied to resource allocation in dynamic wireless environments~\cite{noh2025adaptive} and automated network configuration management~\cite{lira2024large}. While these studies demonstrate the potential of LLMs for network security and optimization, the present work focuses on using an LLM as a workflow-design assistant for resource-aware online AutoML, with intrusion detection and incremental model updating performed locally by online learning algorithms.

As a result, this work addresses the lack of an LLM-assisted workflow for resource-aware online IoT IDS design, where feature-subset construction, online model-family selection, hyperparameter search, and multi-objective evaluation are jointly considered under runtime and memory constraints.

\section{Proposed LLM-Assisted Workflow}

A resource-aware online AutoML pipeline for intrusion detection converts network traffic data and deployment requirements into evaluated online IDS configurations. At a general level, the pipeline contains three functional components. The first prepares the data and defines candidate feature representations for online learning. The second explores incremental learning algorithms and their hyperparameter configurations using a streaming evaluation protocol, such as prequential test-then-train evaluation. The third compares the evaluated configurations according to detection and resource objectives. In resource-constrained IoT environments, these objectives typically include predictive performance, processing time per sample, and model memory usage. The proposed workflow reduces manual design effort by transferring key workflow-design decisions from the expert to the LLM.

The proposed LLM-assisted workflow implements these three general components as an end-to-end procedure that transforms a structured dataset profile into locally evaluated and Pareto-ranked online IDS configurations.
In the first stage, the LLM supports data and feature engineering using a structured dataset profile rather than the raw traffic records. In the second stage, the LLM generates the model-selection and hyperparameter-optimization script for online learning experiments. In the third stage, the LLM generates the evaluation script that analyzes the executed results using Pareto-based multi-objective selection. 
Across the three stages, the LLM generates structured recommendations and executable scripts, while the raw dataset and experimental evaluation remain within the local execution environment. Figure~\ref{fig:proposed_framework} illustrates the overall LLM-assisted resource-aware online AutoML workflow. Algorithm~\ref{alg:llm_online_automl}
summarizes the main computational steps of the
proposed workflow, including LLM-assisted
workflow generation, local prequential
evaluation, and Pareto-based
configuration selection.

\begin{figure*}[!t]
\centering
\resizebox{\textwidth}{!}{%
\begin{tikzpicture}[
font=\scriptsize,
>=Latex,
node distance=6mm and 7mm,
block/.style={
draw,
rounded corners,
align=center,
minimum height=8mm,
text width=25mm
},
data/.style={
block,
fill=gray!10,
draw=gray!70!black
},
llm/.style={
block,
fill=blue!7,
draw=blue!60!black
},
local/.style={
block,
fill=orange!10,
draw=orange!70!black
},
file/.style={
block,
fill=green!8,
draw=green!50!black
},
prompt/.style={
block,
fill=purple!7,
draw=purple!60!black
},
arrow/.style={
->,
thick
},
dashedarrow/.style={
->,
thick,
dashed
},
phase/.style={
draw,
dashed,
rounded corners=3pt,
inner sep=3mm,
line width=0.8pt
},
offlinephase/.style={
phase,
draw=blue!60!black,
fill=blue!2
},
onlinephase/.style={
phase,
draw=orange!75!black,
fill=orange!3
},
postphase/.style={
phase,
draw=green!55!black,
fill=green!2
},
phasetitle/.style={
font=\scriptsize\bfseries,
fill=white,
draw=none,
inner xsep=1.5mm,
inner ysep=0.6mm,
align=left
}
]

\node[data] (raw) {
Network Traffic dataset
};

\node[
local,
below=11mm of raw
] (profile) {
Local dataset\\
profile generation\\
from feature statistics
};

\node[
file,
below=of profile
] (profilejson) {
Dataset profile\\
};

\node[
prompt,
below=14.75mm of profilejson,
xshift=2mm
] (prompts) {
Task-specific\\
prompts
};

\node[
llm,
right=18mm of profilejson
] (stage1) {
LLM assistant\\
Stage 1\\
data preprocessing and\\
feature selection
};

\node[
file,
right=of stage1,
text width=29mm
] (recjson) {
Stage 1\\
recommendation file\
preprocessing rules and\\
feature subsets
};

\node[
llm,
below=10mm of stage1
] (stage2) {
LLM assistant\\
Stage 2\\
model selection and\\
hyperparameter search
};

\node[
file,
right=of stage2
] (script2) {
Generated\\
Stage 2 script
};

\node[
local,
right=of script2,
text width=38mm
] (exec2) {
Prequential online-learning loop\\
for each incoming sample
};

\node[
file,
right=of exec2,
text width=34mm
] (csv2) {
Stage 2 results\\
for each configuration:\\
macro F1, runtime, model size
};

\node[
llm,
below=15mm of stage2
] (stage3) {
LLM assistant\\
Stage 3\\
candidate-configuration\\
evaluation
};

\node[
file,
right=of stage3
] (script3) {
Generated\\
Stage 3 script
};

\node[
local,
right=of script3,
text width=39mm
] (exec3) {
Multi-objective Pareto-dominance\\
evaluation and ranking\\
using F1 score, runtime,\\
and model size
};

\node[
file,
right=of exec3,
text width=33mm
] (final) {
Pareto-ranked configurations:\\
best configuration\\
for each model family
};

\begin{scope}[on background layer]

\node[
offlinephase,
fit=(profile)
    (profilejson)
    (prompts)
    (stage1)
    (recjson)
    (stage2)
    (script2)
] (offlinedesign) {};

\node[
onlinephase,
fit=(exec2)
    (csv2)
] (onlineevaluation) {};

\node[
postphase,
fit=(stage3)
    (script3)
    (exec3)
    (final)
] (offlinepost) {};

\end{scope}

\draw[arrow] (raw) -- (profile);
\draw[arrow] (profile) -- (profilejson);

\draw[arrow] (profilejson) -- (stage1);
\draw[arrow] (stage1) -- (recjson);

\path
(prompts.east)
-- ++(9mm,0)
coordinate (promptbus);

\draw[arrow]
(prompts.east)
-- (promptbus);

\draw[arrow]
(promptbus)
|- (stage1.west);

\draw[arrow]
(promptbus)
-- (stage2.west);

\draw[arrow]
(promptbus)
|- (stage3.west);

\draw[arrow]
(profilejson.east)
to[out=0,in=180]
(stage2.north west);

\path
($(recjson.east)+(7mm,0mm)$)
coordinate (recjsonright);

\path
($(stage2.north)+(0mm,5mm)$)
coordinate (stage2top);

\path
(recjsonright |- stage2top)
coordinate (routecorner);

\draw[arrow]
(recjson.east)
-- (recjsonright)
-- (routecorner)
-- (stage2top)
-- (stage2.north);

\draw[arrow]
(stage2)
-- (script2);

\draw[arrow]
(script2)
-- (exec2);

\draw[arrow]
(exec2)
-- (csv2);

\path
(raw.east)
++(8mm,0mm)
coordinate (rawtop);

\path
(exec2.north |- rawtop)
coordinate (exectop);

\draw[dashedarrow]
(raw.east)
-- (rawtop)
--
node[
above,
pos=0.55,
align=center,
fill=white,
inner sep=1pt
] {
raw traffic stream\\
remains local
}
(exectop)
-- (exec2.north);

\path
($(csv2.east)+(7mm,0mm)$)
coordinate (csv2right);

\path
($(stage3.north)+(0mm,5mm)$)
coordinate (stage3top);

\path
(csv2right |- stage3top)
coordinate (csvroutecorner);

\draw[arrow]
(csv2.east)
-- (csv2right)
-- (csvroutecorner)
-- (stage3top)
-- (stage3.north);

\draw[arrow]
(stage3)
-- (script3);

\draw[arrow]
(script3)
-- (exec3);

\draw[arrow]
(exec3)
-- (final);

\node[
phasetitle,
text=blue!60!black,
anchor=south west
] at ($(offlinedesign.north west)+(32mm,-2mm)$) {
Offline workflow design and preparation
};

\node[
phasetitle,
text=orange!75!black,
anchor=south west
] at ($(onlineevaluation.north west)+(30mm,-2mm)$) {
Online local predeployment evaluation
};

\node[
phasetitle,
text=green!50!black,
anchor=south west
] at ($(offlinepost.north west)+(52mm,-25mm)$) {
Offline post-evaluation and configuration selection
};

\end{tikzpicture}%
}

\caption{Overview of the proposed LLM-assisted resource-aware online AutoML workflow for IoT intrusion detection.}
\label{fig:proposed_framework}
\end{figure*}
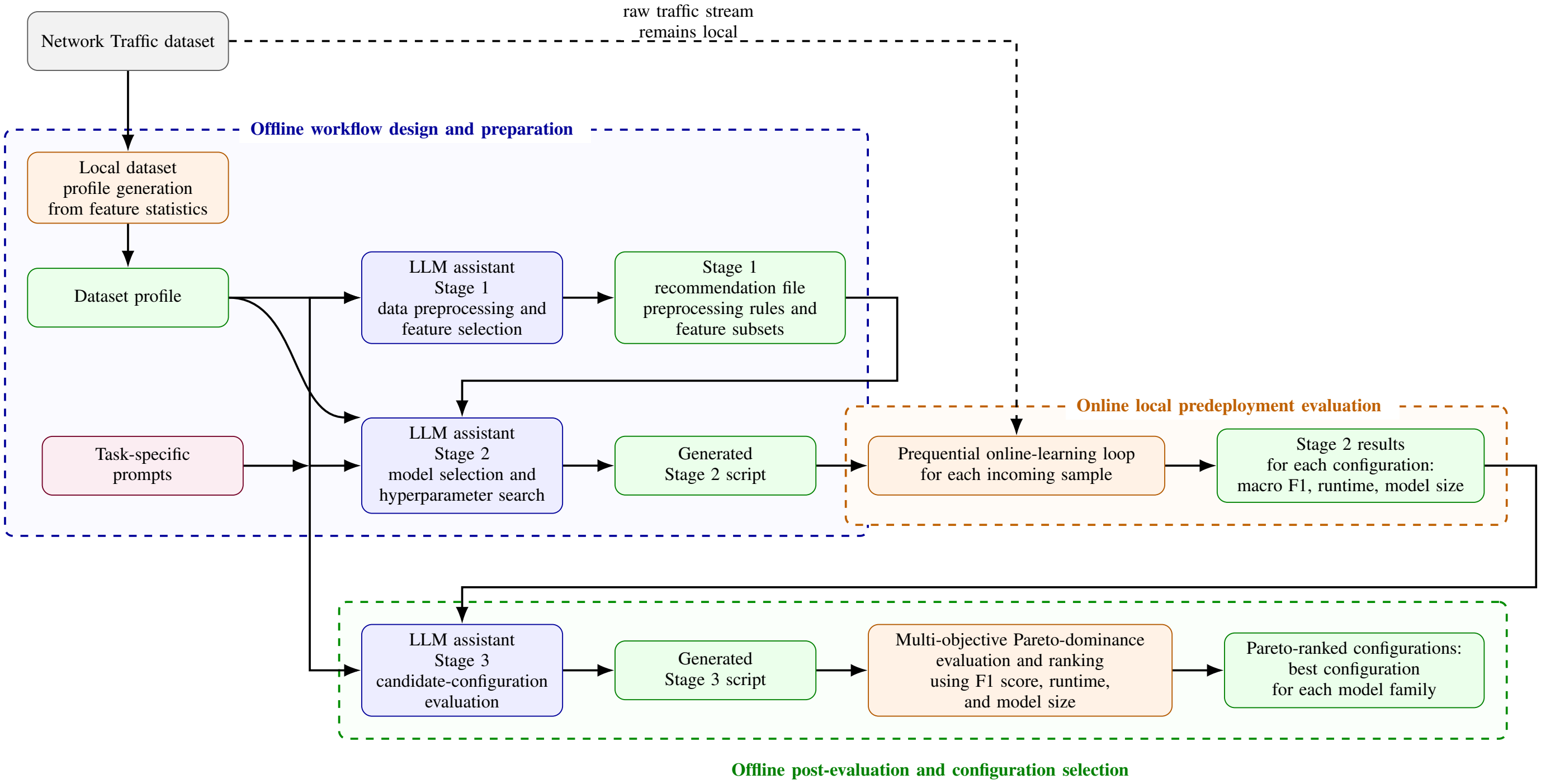

\begin{figure*}[t]
\centering
\begin{minipage}{0.95\textwidth}

\refstepcounter{algorithm}
\noindent\textbf{Algorithm \thealgorithm:
LLM-Assisted Resource-Aware Online AutoML for IoT Intrusion Detection}
\label{alg:llm_online_automl}

\vspace{4pt}
\hrule
\vspace{6pt}

\begin{algorithmic}[1]

\Require Network traffic dataset $D$;
task-specific prompts $P_1$, $P_2$, and $P_3$
\Ensure Pareto-ranked online IDS configurations

\Statex \textbf{Local dataset profiling}

\State Generate structured dataset profile
$D_{\mathrm{profile}}$ locally from $D$
using a locally executed profiling script

\Statex \textbf{Stage 1: Data and feature engineering}

\State $R_1 \gets
\operatorname{LLM}(D_{\mathrm{profile}},P_1)$

\State Validate recommendation file $R_1$ locally
and extract candidate feature subsets $\mathcal{F}$
and preprocessing guidance

\Statex \textbf{Stage 2: Model selection and
hyperparameter optimization}

\State $G_2 \gets
\operatorname{LLM}(D_{\mathrm{profile}},R_1,P_2)$

\State Validate generated script $G_2$ locally

\Statex \textit{Execute $G_2$ locally as follows:}

\State Construct candidate configurations
$\mathcal{C}$ using $\mathcal{F}$,
online models, and hyperparameter settings

\ForAll{$c \in \mathcal{C}$}

    \State Initialize online model $M_c$
    and evaluation metrics

    \ForAll{$(x_t,y_t) \in D$ in temporal order}

        \State Apply the selected preprocessing
        and feature subset for $c$ to $x_t$

        \State $\hat{y}_t \gets
        M_c.\operatorname{predict}(x_t)$

        \State Update evaluation metrics
        using $(\hat{y}_t,y_t)$

        \State $M_c.\operatorname{learn}(x_t,y_t)$

    \EndFor

    \State Record macro F1 $F(c)$,
    prediction runtime $T(c)$,
    and model size $Z(c)$

\EndFor

\State Save evaluation results to CSV file $R_2$

\Statex \textbf{Stage 3: Pareto-based
candidate-configuration evaluation}

\State $G_3 \gets
\operatorname{LLM}(R_2,P_3)$

\State Validate generated script $G_3$ locally

\Statex \textit{Execute $G_3$ locally as follows:}

\State Load evaluated configurations
and their metrics from $R_2$

\State Apply Pareto non-dominated sorting
using $\max F(c)$, $\min T(c)$,
and $\min Z(c)$

\State Identify Pareto-optimal configurations
and rank candidates according to
the specified selection criteria

\State Save Pareto-ranked configurations
and associated evaluation results

\State \Return Pareto-ranked
online IDS configurations

\end{algorithmic}

\vspace{4pt}
\hrule

\end{minipage}
\end{figure*}

The workflow separates offline design and configuration selection from online model execution. Stage 1 is an offline design step for generating preprocessing and feature-engineering recommendations, while Stage 3 is an offline post-evaluation step for ranking the evaluated configurations. Stage 2 includes two phases: an offline design phase, in which the LLM generates the model-selection and hyperparameter-optimization script, and an online predeployment evaluation phase conducted locally, in which candidate models operate online by sequentially predicting and updating on temporally ordered traffic using the prequential test-then-train protocol. The LLM is not involved in live prediction, model updating, or drift adaptation during deployment.

\subsection{Stage 1: Data and Feature Engineering}

In Stage 1, the objective is to transform the expert-designed preprocessing and feature selection process into an LLM-assisted module that operates from a structured dataset profile.

Before Stage 1, a structured dataset profile is generated locally using a
Python profiling utility created through a separate, one-time LLM interaction. This preparatory interaction is not considered a stage of the evaluated
three-stage workflow.
The LLM receives only the profiling requirements and output specification; it does not receive or access the raw dataset. Human input is limited to defining the statistics to be reported, selecting the sampling and chunk-processing parameters, reviewing the generated script, configuring the local file paths, and verifying the resulting outputs. The script uses the first 100,000 records (approximately 0.45\% of the full dataset of 22,339,021 records) to calculate sample-based feature summaries, including data type, missing-value rate, number of unique values, uniqueness ratio, representative values, most frequent values, and numerical summary statistics when applicable.
It also scans the dataset in chunks of 200,000 records to determine the total number of rows and the full-dataset missing and non-missing counts. The resulting dataset-profile is checked locally and provided to the LLM assistant as the input to Stage 1. The raw dataset remains within the local environment, and no manual feature-by-feature profiling is performed.

Based on this input, the LLM assistant is prompted to analyze the dataset profile and generate data cleaning and feature engineering recommendations. Specifically, the prompt instructs the assistant to infer the likely role of each feature, such as predictive traffic feature, label or target variable, timestamp or ordering variable, identifier-like variable, metadata variable, unusable variable, or uncertain variable. Based on this role inference, the assistant recommends features to remove, candidate predictive features to retain, preprocessing steps required before online learning, and three deployment-oriented feature subsets.

The LLM assistant is prompted to generate feature subsets that satisfy different resource and detection requirements, including a compact subset for low latency edge deployment, a balanced subset for gateway-level monitoring, and a performance-oriented subset for stronger detection capability. These subsets provide the candidate feature configurations that are later evaluated under the online model selection and hyperparameter optimization stage.

Therefore, the output of Stage 1 is a recommendation file generated by the LLM assistant. This file contains the inferred role of each feature, the features recommended for removal, the candidate predictive features to retain, the preprocessing steps required before online learning, and three deployment-oriented feature subsets. This file is then used as an input to Stage 2 for online model selection and hyperparameter optimization.

\subsection{Stage 2: Model Selection and Hyperparameter Optimization}

In Stage 2, the LLM assistant generates the executable model-selection and hyperparameter-optimization script. The assistant receives the dataset profile and the Stage 1 recommendation file, which contains the selected feature subsets and preprocessing guidance. Based on these inputs, the assistant is prompted to generate a script that applies the Stage 1 feature recommendations, defines a compact search space of online tree-based and tree-ensemble classifiers, and specifies the corresponding hyperparameter settings.

The search space focuses on online tree-based and tree-ensemble learners because this model family is commonly used for streaming intrusion detection. Online trees and adaptive tree ensembles, such as Hoeffding-based trees and Adaptive Random Forest variants, can process samples sequentially and update their models incrementally. Some of these learners also include built-in mechanisms intended to respond to changes in the data stream.
This feature makes them suitable for resource-aware online IDS design, where detection performance must be balanced with runtime and memory constraints ~\cite{shahraki2022comparative, 
abdulboriy2024incremental,
pederzoli2025noctowl,
kipruto2026scalable}.

The prompt also instructs the assistant to implement incremental model updating through prequential test-then-train evaluation. Specifically, the script evaluates each candidate configuration using a prequential test-then-train protocol.
Prequential evaluation, also called test-then-train evaluation, is a streaming evaluation protocol in which each incoming sample is first used to test the current model and is then used to update the model. This protocol reflects online IDS deployment, where the detector must make a prediction before learning from the newly observed labeled instance. It also avoids random train-test splitting, which can introduce temporal leakage in streaming traffic data.
In this way, each incoming labeled sample updates the active learner incrementally, allowing the model to update incrementally as new labeled traffic samples arrive~\cite{gomes2017adaptive, manapragada2022extremely, esteban2024hoeffding}.

The proposed model-selection stage includes online learners with different incremental and drift-response capabilities. The LLM does not directly monitor the traffic stream, detect drift, or control model adaptation. Instead, it generates the model-selection and hyperparameter-optimization code, which is executed locally using the selected learners. During prequential evaluation, each learner predicts and updates sequentially according to its implementation.

The candidate models support incremental learning and differ in their built-in drift-detection and adaptation mechanisms.
Hoeffding Tree, also known as the Very Fast Decision Tree, is an incremental learner that uses the Hoeffding bound to determine when sufficient samples have been observed to split a leaf node. It continuously updates as new instances arrive but does not include an explicit drift-detection or recovery mechanism~\cite{domingos2000mining}. Hoeffding Adaptive Tree extends Hoeffding Tree by using a drift detector to monitor predictive performance and create alternate subtrees when deterioration is detected. An alternate subtree can replace the corresponding original branch when it becomes more accurate~\cite{bifet2009adaptive}. Adaptive Random Forest combines online decision trees, resampling, and random feature subspaces with warning and drift detectors applied to individual base learners. Warning signals can initiate the training of background trees, while confirmed drift can cause affected trees to be selectively replaced~\cite{gomes2017adaptive}. Streaming Random Patches combines online resampling with random feature subspaces to increase diversity among its base learners. Depending on its configuration, it can also use warning and drift detectors to train background learners and replace affected ensemble members~\cite{ gomes2019streaming}. Extremely Fast Decision Tree implements the Hoeffding Anytime Tree approach, allowing earlier split decisions to be reconsidered and replaced as additional streaming samples become available. However, it does not include an explicit drift-detection mechanism~\cite{manapragada2018extremely}. Aggregated Mondrian Forest incrementally updates an ensemble of Mondrian trees and aggregates predictions over tree prunings, but its standard formulation does not include an explicit drift-detection or learner-reset mechanism~\cite{mourtada2021amf}. Therefore, these models provide different levels of adaptation, ranging from continuous incremental updating to explicit drift detection and model replacement, while avoiding complete retraining as new traffic arrives. 
The AutoML process evaluates the predictive performance and resource requirements of these online learners, including models with built-in drift-handling mechanisms.
Because drift monitoring, background learners, and model-replacement operations may increase runtime and memory consumption, the Pareto-based evaluation jointly considers macro F1 score, runtime per sample, and model size when selecting deployment-oriented configurations.

For each configuration, the generated script records the feature subset, model family, hyperparameter setting, accuracy, macro F1 score, runtime per sample, and approximate model size. These measurements are saved and are later used for resource-aware configuration ranking. The generated script is executed on the local machine, and the output file is provided to the LLM assistant as the input for Stage 3.

\begin{table*}[t]
\caption{Summary of the prompts used in the three workflow stages.}
\label{tab:prompt_summary}
\centering
\footnotesize
\setlength{\tabcolsep}{3pt}
\renewcommand{\arraystretch}{1.1}
\begin{tabular}{|p{1cm}|p{2.6cm}|p{5.9cm}|p{3.6cm}|p{3.6cm}|}
\hline
\textbf{Stage} & \textbf{Input artifacts} & \textbf{Prompt constraints} & \textbf{LLM-selected decisions} & \textbf{Output and validation} \\
\hline
Stage 1 & Dataset-profile JSON and Stage 1 prompt. & Infer feature roles; identify features to remove and candidate predictive features; recommend preprocessing steps; exclude labels, timestamps, and leakage-prone variables; avoid inventing features; and produce compact, balanced, and performance-oriented feature subsets in a predefined JSON format. & Removed features, retained features, preprocessing recommendations, and the size and composition of each feature subset. & Stage 1 recommendation JSON. Its structure and referenced feature names are checked locally. \\
\hline
Stage 2 & Dataset-profile JSON, Stage 1 recommendation JSON, and Stage 2 prompt. & Apply the Stage 1 recommendations; use only the Stage 1 feature subsets; handle categorical, numeric-like, and missing values; use River online tree-based and tree-ensemble classifiers; define a compact model and hyperparameter search space; apply prequential test-then-train evaluation; and record accuracy, macro F1 score, runtime, and model size. & Model families, hyperparameters, hyperparameter values, preprocessing implementation, and resulting search-space size. & Executable Python script. It is executed locally, and the metrics are saved in the Stage 2 results CSV. \\
\hline
Stage 3 & Stage 2 results CSV and Stage 3 prompt. & Verify the required result features; maximize macro F1 score while minimizing runtime and model size; identify and rank Pareto-front candidates; select the best configuration for each model family; and generate performance-first, balanced-gateway, and memory-constrained deployment profiles. & Pareto-comparison implementation, ranking logic, and output-generation code. & Executable Python script. It is executed locally, and the generated rankings and CSV files are checked locally. \\
\hline
\end{tabular}
\end{table*}

\subsection{Stage 3: Pareto-Based Candidate-Configuration Evaluation}

In Stage 3, the LLM assistant generates the candidate-configuration evaluation script for analyzing the Stage 2 results.
The assistant receives only the output file from Stage 2, which contains the evaluated candidate configurations and their corresponding performance and resource measurements.

Based on this input, the assistant is prompted to generate a script that applies deterministic Pareto-based non-dominated sorting.
The candidate-configuration evaluation stage is formulated as a multi-objective optimization problem. Unlike single-objective optimization, which selects the configuration with the best value for one metric, multi-objective optimization evaluates several competing objectives simultaneously. In resource-aware IDS deployment, these objectives conflict with one another because higher detection performance may require larger models or higher per-sample runtime. Therefore, this work evaluates each candidate configuration using three objectives: maximizing macro F1 score, minimizing runtime per sample, and minimizing model size.
Macro F1 score is used as the primary detection metric because it gives equal importance to the normal and attack classes by averaging the F1 score computed for each class. This is useful for intrusion detection because class imbalance can make accuracy misleading.

Let $\mathcal{C}=\{c_1,c_2,\ldots,c_N\}$ denote the set of candidate configurations. For each configuration $c_i$, let $F(c_i)$ denote its macro F1 score, $T(c_i)$ its runtime per sample, and $S(c_i)$ its model size. The multi-objective selection problem is expressed as

\begin{equation}
\min_{c_i\in\mathcal{C}}
\left[
-F(c_i),
T(c_i),
S(c_i)
\right],
\end{equation}

where macro F1 is maximized, while runtime per sample and model size are minimized. For a problem with $K$ classes, macro F1 is calculated as

\begin{equation}
F(c_i)=\frac{1}{K}\sum_{k=1}^{K}
\frac{2P_kR_k}{P_k+R_k},
\end{equation}

where $P_k$ and $R_k$ denote the precision and recall of class $k$, respectively. In this binary intrusion-detection problem, $K=2$, corresponding to the normal and attack classes.

This multi-objective selection process does not use an evolutionary optimization algorithm. Instead, it applies pairwise Pareto-dominance comparisons followed by non-dominated sorting. Pareto optimality is used to identify configurations that represent non-dominated trade-offs among the objectives. A configuration is Pareto optimal if no other configuration achieves equal or better values in all objectives and a strictly better value in at least one objective~\cite{li2023multi}.

A configuration $c_i$ dominates another configuration $c_j$, denoted by $c_i \succ c_j$, if

\begin{equation}
F(c_i)\geq F(c_j),\qquad
T(c_i)\leq T(c_j),\qquad
S(c_i)\leq S(c_j),
\end{equation}

and at least one of these inequalities is strict. Therefore, a configuration belongs to the first Pareto front if no other candidate dominates it:

\begin{equation}
\mathcal{F}_1=
\left\{
c_i\in\mathcal{C}\mid
\nexists \, c_j\in\mathcal{C}:c_j\succ c_i
\right\}.
\end{equation}

The generated script is executed on the local machine, and the final ranked outputs are saved for analysis.

In addition to identifying Pareto-optimal configurations within each workflow, a global Pareto analysis is performed to compare configurations across all four experimental settings. The analysis combines the Pareto-optimal configurations obtained from the LLM-assisted workflow, the expert-designed reference workflow, and the two ablation settings. Pareto dominance is then recalculated over the combined set using the same three objectives: maximizing macro F1 score while minimizing prediction runtime per sample and model size. This analysis identifies the configurations that remain non-dominated when all four settings are considered jointly.

Overall, the proposed workflow provides several advantages. First, it reduces the expert effort required to design an online intrusion detection pipeline by using the LLM to generate preprocessing recommendations, feature subsets, model-search code, hyperparameter configurations, and multi-objective evaluation logic.  
Second, it includes incremental learners and learners with built-in drift-handling capabilities under a prequential evaluation protocol.
Third, it incorporates deployment requirements directly into workflow selection by jointly considering detection performance, runtime per sample, and model size. Finally, its modular three-stage structure and standardized intermediate outputs improve transparency, reproducibility, and the ability to inspect or modify individual workflow components.

\section{Experimental Setup}

\subsection{LLM Interactions}

All LLM interactions for the main workflow are conducted using Claude Sonnet 4.6 through the Claude Code command-line interface in a local terminal.
The LLM was used with the default Claude Code settings, without manually specifying sampling parameters.
The workflow uses three independent one-shot sessions, corresponding to the three workflow stages. Each session consists of one task-specific prompt and one generated response.
Claude Code is used only to generate the requested recommendation files and Python scripts. It does not execute the generated scripts, access the raw traffic dataset, or perform experimental validation during the LLM sessions.
After each stage is completed, the Claude Code session is terminated, and the subsequent stage is initiated in a fresh terminal session. No previous conversational history is resumed or shared across stages.

The three stage-specific prompts and their corresponding generated output files are provided in our public GitHub repository. Based on the saved files, the estimated token counts for the prompts in Stages 1, 2, and 3 are approximately 606, 564, and 359, respectively, while the corresponding generated output files contain approximately 5,149, 3,359, and 1,066 tokens, respectively. These estimates are based on approximately four characters per token reported in Anthropic's documentation~\cite{anthropic_pricing_2026} and represent the saved prompt text and generated outputs rather than the actual LLM token consumption, as they exclude additional input files and processing overhead.
Regarding monetary cost, Claude Code can be accessed through the Claude Pro subscription, which costs US\$200 annually and includes Claude Code usage subject to subscription limits. Under this subscription model, no additional per-interaction charges are incurred within the included usage allowance.

For each session, Claude Code is given access only to the stage-specific input files defined for that stage. Stage 1 receives only the structured dataset-profile JSON file and the Stage 1 prompt. Stage 2 receives only the dataset-profile JSON file, the Stage 1 recommendation JSON file, and the Stage 2 prompt. Stage 3 receives only the Stage 2 results CSV file and the Stage 3 prompt. Thus, information is transferred between stages only through the explicitly defined intermediate JSON and CSV files, rather than through shared conversational context. The raw traffic dataset is not made available to the LLM and is accessed only when the generated scripts are executed locally. The stage-specific prompts define the task boundaries required for experimental consistency, while Table~\ref{tab:prompt_summary} summarizes the prompt-defined constraints and the decisions left to the LLM. The complete prompts are provided with the code in the public GitHub repository.

Each of the three main-stage outputs is generated in a single attempt. No regeneration, repair prompt, or iterative debugging interaction is required. The generated scripts do not encounter logical or syntactic failures that require an additional LLM call. Minor manual adjustments are limited to file-path updates and do not modify the LLM-selected feature subsets, model families, hyperparameter choices, or evaluation logic.

The goal is an end-to-end workflow comparison, where the LLM is allowed to choose the pipeline components and we compare those choices against expert choices.
Under the same dataset, hardware, online evaluation protocol, objective metrics, and local execution environment, the LLM-assisted workflow is allowed to select different feature subsets, model families, and hyperparameter settings.
Table~\ref{tab:fixed_variable_setup} defines the experimental components that are held constant across the LLM-assisted and expert-designed reference workflows, as well as the components that are intentionally allowed to vary.

\begin{table}[!ht]
\centering
\caption{Fixed and variable components in the workflow-level comparison.}
\label{tab:fixed_variable_setup}
\renewcommand{\arraystretch}{1.15}
\scriptsize
\begin{tabular}{p{0.28\linewidth} p{0.64\linewidth}}
\hline
\textbf{Component} & \textbf{Description} \tabularnewline
\hline
Fixed experimental setup & Same dataset, prequential test-then-train protocol, evaluation metrics, hardware/software environment, and optimization objective. \tabularnewline
\hline
Variable workflow decisions & Feature subsets, model families, hyperparameter choices, and search-space construction were allowed to differ between the LLM-assisted and expert-designed reference workflows. \tabularnewline
\hline
\end{tabular}
\end{table}

\subsection{Dataset and Implementation}

The experiments are conducted using the Telemetry, Operating Systems, and Network (ToN)-IoT dataset~\cite{toniot_dataset}, which contains network traffic records collected from an IoT testbed. The dataset includes both normal and attack traffic and provides heterogeneous network-flow attributes that are suitable for evaluating intrusion detection models in IoT environments. In this work, the merged network dataset is used to create the structured dataset profile and is also used as the input stream for online evaluation.

All experiments are conducted on a workstation equipped with an Intel Core i9-12900KF CPU at 3.19 GHz and 64 GB of RAM, running a 64-bit operating system. The implementation is developed in Python 3.13.5, and River library version 0.24.2 is used for online learning models and prequential streaming evaluation~\cite{montiel2021river}.

Runtime was measured using Python's \texttt{time.perf\_counter()} around each prediction call and averaged over all evaluated samples, excluding preprocessing and model updating time. Model size was estimated using the serialized model size obtained through \texttt{sys.getsizeof(pickle.dumps(model))} and converted to megabytes.

The present study evaluates the LLM-assisted workflow using prequential test-then-train streaming evaluation and does not explicitly characterize concept-drift events or quantify post-drift recovery. Although some evaluated learners incorporate built-in drift-detection and adaptation mechanisms, analysis of detected drift points, windowed performance degradation, and recovery time is outside the scope of this workflow-design study and is left for future work.

Furthermore, the prequential evaluation used in this study assumes that the true label of each sample becomes available immediately after prediction, allowing the online learner to update before processing the next sample. In practical data-stream environments, the true label of an incoming instance may not be immediately available and, in partially labeled streams, may never become available for some instances~\cite{ALENCAR2026106325}. The present study does not evaluate delayed, incomplete, or noisy label conditions, and their effects on the LLM-assisted online IDS workflow remain an important direction for future work.

\subsection{LLM-Generated Workflow Configuration}

For the ToN-IoT dataset, the LLM-generated workflow produced specific preprocessing operations, feature subsets, model families, and hyperparameter configurations that were subsequently executed and evaluated locally. The implemented preprocessing operations included removing unsuitable features, converting numerical features stored as text into numeric format, replacing missing or inapplicable categorical values with a fixed category, and identifying categorical features with a limited number of possible values as nominal attributes for the online tree-based models. 
Although the Stage 1 recommendation file suggested ordinal encoding, incremental scaling, and port binning as possible preprocessing operations, these steps were not implemented in the Stage 2 script. Ordinal encoding was unnecessary because the River tree-based models can directly process categorical variables specified as nominal attributes. Incremental scaling was also omitted because tree-based learners make split decisions based on feature thresholds and generally do not require normalized feature ranges. Port binning was not applied because the generated Stage 2 script retained the original port values to preserve service-specific information and avoid introducing manually defined discretization boundaries.

Based on the dataset profile, the LLM considered each feature’s inferred role, data type, sparsity, cardinality, expected predictive relevance, generalization risk, and likely effect on model complexity when constructing the feature subsets. The candidate features were organized into a compact subset of 8 core traffic features for resource-constrained edge deployment, a balanced subset of 16 features for gateway-level monitoring, and a performance-oriented subset containing all 34 candidate features. The subset sizes were not determined using a fixed statistical threshold. Instead, the LLM selected the feature compositions and resulting dimensionalities based on the expected usefulness of each feature and the requested trade-off among detection capability, runtime, and memory usage.

For Stage 2, the generated search space contained three online model families: Hoeffding Tree, Hoeffding Adaptive Tree, and Adaptive Random Forest. For Hoeffding Tree and Hoeffding Adaptive Tree, the search varied the \texttt{grace\_period} over ${50,200}$ and the split-confidence parameter \texttt{delta} over ${10^{-7},10^{-5}}$. For Adaptive Random Forest, the search varied the number of base learners \texttt{n\_models} over ${5,10}$ and the \texttt{grace\_period} over ${50,200}$. Each model family therefore contributed four configurations per feature subset. Across the three feature subsets, the stage 2 script evaluated 36 candidate configurations using the same prequential test-then-train protocol.

\subsection{Expert-Designed Reference Workflow}

For comparison, we use the expert-designed resource-aware online IDS framework proposed in~\cite{dehrouyeh2026resource} as the reference baseline.
The expert-designed reference and LLM-assisted workflows use the same source dataset, temporal ordering, binary classification target, evaluation objectives, and local execution environment. However, their preprocessing, feature-selection, model-selection, and hyperparameter decisions are allowed to differ because these decisions form part of the workflow-level comparison.

In this expert-designed reference workflow, the dataset is preprocessed using predefined cleaning rules, including the removal of features with a high proportion of missing values, identifier and ordering fields such as source and destination IP addresses, ports, and timestamps, and invalid records. The retained categorical features are then encoded for use by the online learning models. Thus, the expert-designed reference and LLM-assisted workflows follow the same general objective of preparing suitable input features for online learning, although they use different preprocessing implementations.

After preprocessing, 16 features are retained. Mutual information is computed on the first 1,000,000 valid records to rank these 16 features. Based on the resulting ranking, feature subsets containing the top 4, 8, 12, and 16 features are constructed, corresponding to 25\%, 50\%, 75\%, and 100\% of the retained features.

Online tree-based and tree-ensemble models are selected by experts, and their hyperparameter search spaces are explicitly defined. The search space includes Hoeffding Tree, Hoeffding Adaptive Tree, Extremely Fast Decision Tree, Adaptive Random Forest, Aggregated Mondrian Forest, and Streaming Random Patches. For each single-tree model, \texttt{max\_depth} is varied over ${\texttt{None}, 50, 20, 10, 5}$ and \texttt{max\_size} is varied over ${100, 50, 20, 10, 5}$, producing 25 configurations per model. For Adaptive Random Forest, \texttt{n\_models} is varied over ${5,10}$ and \texttt{max\_depth} over ${\texttt{None}, 50, 20, 10, 5}$, producing 10 configurations. For Aggregated Mondrian Forest, \texttt{n\_estimators} is varied over ${5,10}$, while for Streaming Random Patches, \texttt{n\_models} is varied over ${5,10}$. The random seed is fixed at 42 for all ensemble models. This fixed-seed setting supports reproducibility and consistent experimental comparisons, following a practice also adopted in recent intrusion detection studies~\cite{almufarreh2026enhancing, yang2026multi}. This results in 89 model and hyperparameter configurations for each feature subset and 356 candidate configurations across the four subsets. Each candidate configuration is evaluated using a prequential test-then-train protocol, in which each incoming sample is first used for prediction and then used to update the online model.

The evaluated configurations are compared using Pareto-based multi-objective selection, with macro F1 score maximized and runtime per sample and model size minimized. This baseline represents an expert-designed AutoML workflow and is used to assess whether the proposed LLM-assisted workflow can produce competitive resource-aware configurations with less manual workflow-design effort.

\subsection{Ablation Study Design}

To further isolate the contribution of the LLM-generated workflow components, two ablation settings are evaluated. The first ablation combines expert-ranked mutual-information feature subsets with the LLM-generated model-family and hyperparameter search space. This setting examines the effect of replacing the LLM-generated feature subsets with expert-designed feature subsets while preserving the LLM-assisted online model-selection process.

The second ablation retains the LLM-generated feature subsets, while replacing the LLM-generated model-family and hyperparameter search space with the expert-designed model search space. This setting examines whether the LLM-generated feature engineering remains effective when paired with a broader expert-defined online model and hyperparameter search space.

Both ablation settings use the same dataset, preprocessing protocol, prequential test-then-train evaluation, objective metrics, hardware environment, and Pareto-based ranking procedure as the main workflow comparison.

\begin{table*}[ht]
\centering
\caption{Best configurations from each online model family selected by the LLM-based and expert-designed reference workflows.}
\label{tab:best_per_model_combined}
\resizebox{\textwidth}{!}{
\small
\begin{tabular}{l l l l c c c c}
\hline
\textbf{Workflow} & \textbf{Model} & \textbf{Feature Configuration} & \textbf{Hyperparameters} & \textbf{Macro F1} & \textbf{Runtime (ms/sample)} & \textbf{Model Size (MB)} 
& \textbf{Is Pareto Front} \\
\hline
LLM-based 
& Adaptive Random Forest 
& Performance, 34 features 
& \texttt{n\_models=10, grace\_period=50} 
& 0.9869 
& 0.0835 
& 2.5329
& True \\

LLM-based 
& Hoeffding Tree 
& Performance, 34 features 
& \texttt{grace\_period=50, delta=1e-05} 
& 0.9719 
& 0.0079 
& 18.4190
& True \\

LLM-based 
& Hoeffding Adaptive Tree 
& Balanced, 16 features 
& \texttt{grace\_period=50, delta=1e-05} 
& 0.9279 
& 0.0128 
& 0.0064
& True \\

\hline

Expert-designed features + LLM model search
& Adaptive Random Forest
& Manual top-ranked, 8 features
& \texttt{n\_models=10, grace\_period=50}
& 0.9768
& 0.0608
& 2.7714
& True \\

Expert-designed features + LLM model search
& Hoeffding Tree
& Manual top-ranked, 8 features
& \texttt{grace\_period=50, delta=1e-05}
& 0.9584
& 0.0054
& 17.4903
& True \\

Expert-designed features + LLM model search
& Hoeffding Adaptive Tree
& Manual top-ranked, 4 features
& \texttt{grace\_period=50, delta=1e-05}
& 0.8176
& 0.0080
& 0.0064
& True \\

\hline

LLM features + expert-designed model search
& Streaming Random Patches
& Balanced, 16 features
& \texttt{n\_models=10}
& 0.9912
& 0.0896
& 7.3913
& True \\

LLM features + expert-designed model search
& Adaptive Random Forest
& Balanced, 16 features
& \texttt{n\_models=10, max\_depth=None}
& 0.9822
& 0.1731
& 3.3418
& False \\

LLM features + expert-designed model search
& Aggregated Mondrian Forest
& Performance, 34 features
& \texttt{n\_estimators=10}
& 0.9938
& 0.3473
& 326.2668
& True \\

LLM features + expert-designed model search
& Hoeffding Tree
& Performance, 34 features
& \texttt{max\_depth=None, max\_size=50.0}
& 0.9477
& 0.0282
& 30.4789
& True \\

LLM features + expert-designed model search
& Hoeffding Adaptive Tree
& Balanced, 16 features
& \texttt{max\_depth=20, max\_size=50.0}
& 0.9343
& 0.0510
& 0.0070
& True \\

LLM features + expert-designed model search
& Extremely Fast Decision Tree
& Compact, 8 features
& \texttt{max\_depth=None, max\_size=100.0}
& 0.6623
& 0.0113
& 0.0016
& True \\

\hline

Expert-designed 
& Streaming Random Patches 
& Top-ranked, 12 features 
& \texttt{n\_models=10} 
& 0.9740 
& 2.9841 
& 3.9814
& True \\

Expert-designed  
& Adaptive Random Forest 
& Top-ranked, 8 features 
& \texttt{n\_models=5, max\_depth=10} 
& 0.9537 
& 0.2418 
& 0.9014
& True \\

Expert-designed  
& Aggregated Mondrian Forest 
& Top-ranked, 16 features 
& \texttt{n\_estimators=10} 
& 0.9489 
& 0.9103 
& 59.5857
& True \\

Expert-designed 
& Hoeffding Tree 
& Top-ranked, 12 features 
& \texttt{max\_depth=None, max\_size=5.0} 
& 0.9410 
& 0.0610 
& 5.1582
& True \\

Expert-designed 
& Hoeffding Adaptive Tree 
& Top-ranked, 16 features 
& \texttt{max\_depth=50, max\_size=50.0} 
& 0.6825 
& 0.0704 
& 0.0070
& True \\

Expert-designed 
& Extremely Fast Decision Tree 
& Top-ranked, 4 features 
& \texttt{max\_depth=20, max\_size=10.0} 
& 0.4930 
& 0.0247 
& 0.0015
& True \\
\hline
\end{tabular}
}
\end{table*}

\section{Results and Discussion}

\subsection{Workflow Comparison}

The results show that the two workflows differ in the feature and model choices that survive the search process. The expert-designed workflow retains a smaller and more conservative feature space, mainly based on core traffic, packet, DNS, and HTTP count features. In contrast, the LLM-assisted workflow retains a larger set of protocol, traffic-volume, DNS, SSL, HTTP, and weird-event features as candidate predictive variables. The selected model families, tuned hyperparameters, and final hyperparameter values for both the LLM-assisted and expert-designed workflows are reported in Table~\ref{tab:best_per_model_combined}.

The LLM-assisted workflow reduces manual design effort by generating feature-engineering recommendations, a model-selection and hyperparameter-optimization script, and a Pareto-based evaluation script from structured prompts and dataset profiles. The reduction in manual effort refers to automating workflow-design decisions rather than a quantified reduction in development time. The Stage 2 script also defines a smaller search space for identifying the final configurations. The LLM-generated search space includes three feature subsets and 12 model-hyperparameter configurations per subset, resulting in 36 total experiments. In contrast, the expert-designed search space includes four feature subsets and 89 model-hyperparameter configurations per subset, resulting in 356 total experiments. Therefore, the expert-designed search space is approximately 9.9 times larger than the LLM-generated search space. Despite this smaller search space, execution of the LLM-assisted workflow yields the best overall resource-performance trade-off. This comparison suggests that the LLM-generated model and hyperparameter choices define a more targeted search space, likely guided by the model’s learned knowledge of online tree-based classifiers and resource-aware intrusion detection settings.

At the workflow level, the total candidate-evaluation cost generally increases with the number of evaluated configurations and the stream length. For individual online learners, processing time and memory requirements depend on feature dimensionality and model complexity. For tree ensembles, these requirements also depend on the number and size of the constituent trees, including their depth. Therefore, the smaller search space of the LLM-assisted workflow can reduce the overall evaluation cost, although total workflow execution time and peak memory consumption were not separately measured in this study.

Table~\ref{tab:best_per_model_combined} compares the best configuration obtained from each online model family under the LLM-based and expert-designed workflows. For each model family, the reported configuration is selected by highest macro F1 score, followed by lower runtime per sample and then smaller model size as successive tie-breaking criteria. Its Pareto-front membership is evaluated separately across all candidates in the corresponding workflow. If another candidate achieves an equal or higher macro F1 score, an equal or lower runtime, and an equal or smaller model size, with a strict improvement in at least one objective, the reported configuration is not considered Pareto optimal.

The results show that the LLM-based workflow produces highly competitive configurations. The LLM-selected Adaptive Random Forest achieves a macro F1 score of 0.9869, with a runtime of 0.0835 ms/sample and a model size of 2.5329 MB. This result outperforms the best expert-designed configuration. The strongest expert-designed model is Streaming Random Patches, which achieves a macro F1 score of 0.9740, requires 2.9841 ms/sample, and has a model size of 3.9814 MB. Therefore, the best LLM-based configuration improves detection performance while reducing runtime by approximately 35.7 times and reducing model size by approximately 36.4\% compared with the strongest expert-designed configuration.

For model families evaluated in both workflows, the LLM-based workflow achieves better resource-performance trade-offs than the expert-designed baseline. In particular, the LLM-based Hoeffding Tree reaches a macro F1 score of 0.9719 with a runtime of 0.0079 ms/sample, while the expert-designed Hoeffding Tree achieves a lower macro F1 score of 0.9410 and a higher runtime of 0.0610 ms/sample. A similar trend appears for Hoeffding Adaptive Tree, where the LLM-based configuration achieves a macro F1 score of 0.9279 with a runtime of 0.0128 ms/sample, compared with 0.6825 and 0.0704 ms/sample for the expert-designed configuration. These results show that, for the same online model families, the LLM-generated feature and hyperparameter choices produce higher detection performance and lower latency than the expert-designed configurations.

Overall, the results indicate that LLM-generated workflow components can produce practical resource-aware online IDS configurations. Therefore, LLM-assisted AutoML can reduce manual design burden while preserving competitive deployment-oriented performance.

\subsection{Ablation Study}

Table~\ref{tab:best_per_model_combined} reports the best configurations obtained under the two ablation settings. The first ablation uses expert-ranked mutual-information feature subsets together with the LLM-generated model and hyperparameter search space. The second ablation uses LLM-generated feature subsets together with the expert-designed model and hyperparameter search space. These settings separate the contribution of the feature-subset generation process from that of the model and hyperparameter search-space construction.

In the first ablation setting, moving from expert-designed features combined with the LLM-generated model and hyperparameter search space to the full LLM-based setting produces a consistent increase in macro F1 across all evaluated models. This pattern suggests that the LLM-generated feature subsets make a positive and systematic contribution to predictive performance. Although the Adaptive Random Forest and Hoeffding Tree exhibit only modest improvements, the Hoeffding Adaptive Tree experiences a substantially larger increase. Its macro F1 score rises from 0.8176 to 0.9279, corresponding to an absolute improvement of 0.1103. This result suggests that the LLM-generated feature subsets are particularly important for the Hoeffding Adaptive Tree.

A similar pattern appears when the first ablation is compared with the fully expert-designed workflow. Replacing the expert-designed model and hyperparameter search space with the LLM-generated search space produces a consistent increase in macro F1 across all three models. This pattern suggests that the LLM-generated model-selection and hyperparameter-search component contributes positively to predictive performance. The Adaptive Random Forest and Hoeffding Tree show modest macro F1 improvements, increasing from 0.9537 to 0.9768 and from 0.9410 to 0.9584, respectively. In contrast, the Hoeffding Adaptive Tree improves from 0.6825 to 0.8176, an absolute increase of 0.1351. The larger gain for the Hoeffding Adaptive Tree indicates that the LLM-generated search space is especially beneficial for models that are more sensitive to hyperparameter configuration.

In the second ablation setting, moving from the fully expert-designed setting to one in which only the expert-designed feature subsets are replaced with LLM-generated subsets results in a consistent increase in macro F1 across all evaluated models. Since the expert-designed model and hyperparameter search space remains unchanged, this improvement indicates that the LLM-generated feature subsets contribute meaningfully to predictive performance. The macro-F1 score shows modest increases for the Streaming Random Patches and Hoeffding Tree models. Larger improvements are observed for the other models, especially the Hoeffding Adaptive Tree and Extremely Fast Decision Tree. Their macro-F1 scores increase from 0.6825 to 0.9343 and from 0.4930 to 0.6623, corresponding to absolute gains of 0.2518 and 0.1693, respectively.

When moving from the second ablation setting to the full LLM-based workflow, macro F1 increases from 0.9822 to 0.9869 for the Adaptive Random Forest and from 0.9477 to 0.9719 for the Hoeffding Tree, while it decreases slightly from 0.9343 to 0.9279 for the Hoeffding Adaptive Tree. Since both settings use the same LLM-generated feature subsets, these differences reflect the effect of the model and hyperparameter search space. Overall, this effect is modest and model-dependent.

Furthermore, in the second ablation setting, the selected Adaptive Random Forest configuration does not belong to the global Pareto front. Although it is the performance-first configuration selected for the Adaptive Random Forest family, at least one other candidate in the complete search space achieves equal or better values for macro F1, runtime, and model size, with a strict improvement in at least one of the objectives.

The ablation results therefore indicate that the LLM-generated feature subsets make the stronger contribution to predictive performance, while the effect of the model and hyperparameter search space is more modest and model-dependent.

\subsection{Global Pareto Front Analysis}

To provide an additional multi-objective comparison, the complete Pareto-optimal sets obtained from the four experimental settings were combined into a single candidate set. These settings include the LLM-assisted workflow, the expert-designed reference workflow, expert-designed features combined with the LLM-generated model search, and LLM-generated features combined with the expert-designed model search. The combined set contained 149 configurations, including 20 from the LLM-assisted workflow, 43 from the expert-designed reference workflow, 25 from the expert-feature and LLM-model ablation, and 61 from the LLM-feature and expert-model ablation.

After recalculating Pareto dominance across the combined set using macro F1 score, prediction runtime, and model size, 56 configurations remained globally non-dominated. These included 12 configurations from the LLM-assisted workflow, 10 from the expert-designed reference workflow, 23 from the expert-feature and LLM-model ablation, and 11 from the LLM-feature and expert-model ablation.

\begin{figure*}[t]
    \centering
    \includegraphics[width=0.85\linewidth]{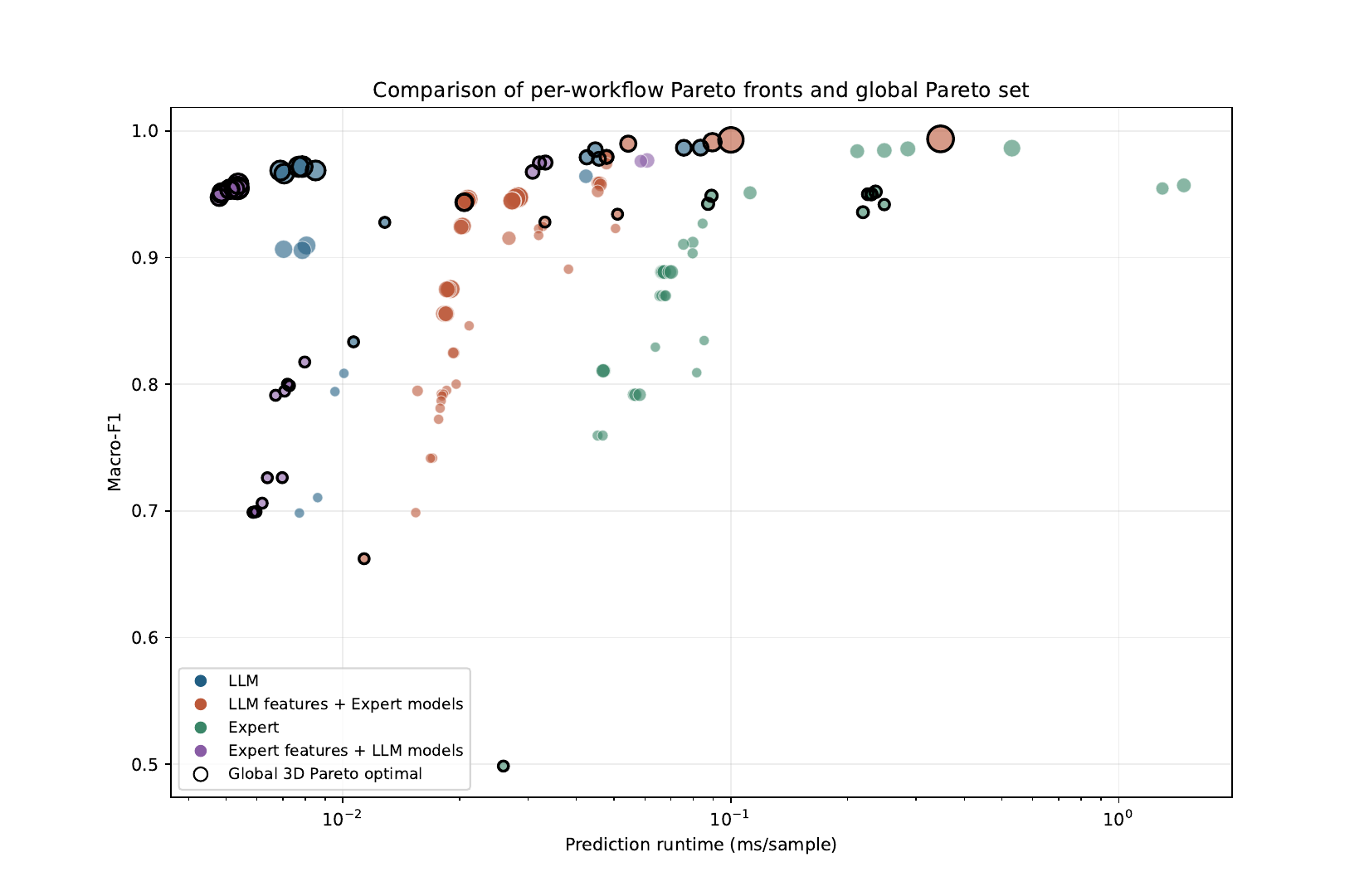}
    \caption{Global Pareto comparison across the four experimental settings. Macro F1 score and prediction runtime are shown on the vertical and horizontal axes, respectively, while marker area scales with $\log(1+\text{model size in MB})$. Colors distinguish the four experimental settings. Black rings identify globally non-dominated configurations considering all three objectives: macro F1 score, prediction runtime, and model size.}
    \label{fig:pareto_scatter}
\end{figure*}

Fig.~\ref{fig:pareto_scatter} illustrates the distribution of the configurations across macro F1 score and prediction runtime, with marker area representing model size. The globally non-dominated configurations are highlighted to distinguish them from configurations that are Pareto optimal within an individual workflow but become dominated when evaluated against the other settings.

\subsection{Stability Analysis}

To evaluate the stability of the LLM-generated Stage 1 recommendations, the same data and feature engineering prompt was executed ten times using the same structured dataset profile described earlier. For each run, we compared the generated feature-role assignments, recommended removed features, candidate predictive features, and three deployment-oriented feature subsets.
Pairwise stability was measured using the Jaccard similarity~\cite{gerasimou2024characterization} between the selected sets from each pair of runs:
\begin{equation}
J(A_i,A_j)=\frac{\lvert A_i \cap A_j \rvert}{\lvert A_i \cup A_j \rvert}.
\end{equation}
A higher Jaccard value indicates stronger overlap between two repeated LLM outputs.

Across the ten runs, the LLM analyzed the same 46 features in every run. Among these features, 35 out of 46 received identical role assignments across all runs, while 39 out of 46 reached at least 90\% role agreement. Table~\ref{tab:stage1_stability} summarizes the stability of the main Stage 1 outputs. The candidate feature set showed high stability, with an average Jaccard similarity of 0.925. The compact, balanced, and performance feature subsets also showed strong agreement, with average Jaccard similarities of 0.888, 0.875, and 0.850, respectively. These results indicate that the LLM produced consistent Stage 1 recommendations across repeated executions.

\begin{table}[H]
\centering
\footnotesize
\caption{Stability of repeated Stage 1 LLM recommendations over ten runs.}
\label{tab:stage1_stability}
\begin{tabular}{lcc}
\hline
\textbf{Stage 1 output} & \textbf{Size, mean $\pm$ std} & \textbf{Mean Jaccard} \\
\hline
Removed features & $11.30 \pm 1.25$ & 0.788 \\
Candidate features & $34.20 \pm 0.92$ & 0.925 \\
Compact feature subset & $8.40 \pm 0.70$ & 0.888 \\
Balanced feature subset & $16.30 \pm 1.64$ & 0.875 \\
Performance feature subset & $31.60 \pm 3.60$ & 0.850 \\
\hline
\end{tabular}
\end{table}

For the main consensus decisions, the LLM consistently removed timestamp, identifier, target, and low-quality text fields. In particular, \texttt{ts}, \texttt{src\_ip}, \texttt{dst\_ip}, \texttt{label}, \texttt{type}, \texttt{http\_referrer}, \texttt{ssl\_subject}, and \texttt{ssl\_issuer} were removed in all ten runs. This indicates stable avoidance of temporal leakage, identifier leakage, target leakage, and non-generalizable fields. The compact feature subset was also highly stable. Core traffic features such as protocol, duration, byte counts, packet counts, and connection state were selected in all ten runs, while destination port was selected in nine out of ten runs.

The less stable role assignments were concentrated in sparse, high-cardinality, or protocol-specific fields, including \texttt{http\_uri}, \texttt{http\_user\_agent}, \texttt{dns\_query}, \texttt{http\_orig\_mime\_types}, and selected \texttt{weird} fields. This variation is expected because these fields involve a tradeoff between possible predictive value, online encoding cost, sparsity, and cross-deployment generalization risk. In contrast, the core traffic, packet, byte, port, protocol, and connection-state features were selected consistently. Therefore, the repeated-run analysis suggests that Stage 1 is stable on the main deployment-relevant design decisions, while uncertainty is mainly limited to ambiguous high-cardinality or sparse fields.

To evaluate the stability of the LLM-generated Stage 2 scripts, the same model-selection and hyperparameter-optimization prompt was executed ten times using the same Stage 1 recommendation file and dataset profile. The generated scripts were compared in terms of selected online model families, hyperparameter search dimensions, and number of candidate configurations.

Across the ten runs, the LLM consistently selected three core online learning families: Hoeffding Tree, Hoeffding Adaptive Tree, and Adaptive Random Forest. These model families appeared in all ten generated scripts, showing that the LLM repeatedly identified the main online tree-based and tree-ensemble classifiers for resource-aware IoT intrusion detection. Additional model families appeared less consistently. Extremely Fast Decision Tree and Streaming Random Patches were each selected in four out of ten runs, while Online Bagging appeared in only one run. Table~\ref{tab:stage2_model_stability} summarizes the model-family selection frequency.

\begin{table}[H]
\centering
\footnotesize
\caption{Stability of Stage 2 model-family selection across ten repeated LLM runs.}
\label{tab:stage2_model_stability}
\begin{tabular}{lc}
\hline
\textbf{Model family} & \textbf{Runs selected} \\
\hline
Hoeffding Tree & 10/10 \\
Hoeffding Adaptive Tree & 10/10 \\
Adaptive Random Forest & 10/10 \\
Extremely Fast Decision Tree & 4/10 \\
Streaming Random Patches & 4/10 \\
Online Bagging & 1/10 \\
\hline
\end{tabular}
\end{table}

The exact hyperparameter search space varied more than the model-family choices. The number of model configurations per feature subset ranged from 6 to 28, with a mean of $13.20 \pm 7.44$. Since each run used three feature subsets, the estimated number of total experiments ranged from 18 to 84, with a mean of $39.60 \pm 22.31$. The pairwise Jaccard similarity of the selected model-family sets was 0.744 on average. This indicates that Stage 2 was highly stable in its core model-family selection, while allowing more flexibility in the optional model families and hyperparameter-grid construction.

The hyperparameter choices also followed consistent themes. For Hoeffding Tree and Hoeffding Adaptive Tree, the LLM most often varied \texttt{grace\_period} and the split-confidence parameter, represented either as \texttt{delta} or \texttt{split\_confidence}. For Adaptive Random Forest and Streaming Random Patches, the most common search dimensions were ensemble size, feature subsampling, and sampling diversity parameters such as \texttt{n\_models}, \texttt{max\_features}, \texttt{subspace\_size}, and \texttt{lambda\_value}. Therefore, the Stage 2 stability analysis shows that the LLM consistently selected appropriate online learning families, while the hyperparameter search space remained adaptive across repeated executions.

Stage 3 differs from Stages 1 and 2 because it does not involve
open-ended feature, model-family, or hyperparameter selection.
Instead, it applies a predefined deterministic evaluation procedure
to a fixed Stage 2 results file. We therefore validated Stage 3
against an independently implemented reference procedure that did
not reuse the generated Pareto-dominance or non-dominated-sorting
functions. Both implementations were applied to the same Stage 2
results, and their Pareto-front membership assignments were compared
configuration by configuration. 
The two procedures produced identical Pareto-front assignments for all evaluated configurations, confirming exact agreement. Repeated execution of Stage 3 also produced identical rankings and output files.

Although the stability analysis demonstrates consistency in LLM-generated workflow decisions across repeated runs, the predictive performance of each independently generated workflow was not evaluated. Assessing performance variability across repeated LLM-generated workflows remains an important direction for future work.

\begin{table*}[t]
\centering
\caption{Comparison of Expert-Designed and LLM-Assisted AutoML on CICIDS2017}
\label{tab:cicids2017_comparison}
\footnotesize
\setlength{\tabcolsep}{5pt}
\begin{tabular}{lllrcccr}
\hline
\textbf{Workflow} & \textbf{Model} & \textbf{Feature Subset}
& \textbf{\# Features} & \textbf{Macro-F1}
& \textbf{Time (ms/sample)} & \textbf{Size (MB)}
& \textbf{Pareto} \\
\hline
Expert & Streaming Random Patches  & Top 100\% & 23 & 0.9789 & 0.1308 & 74.83 & Yes \\
Expert & Aggregated Mondrian Forest  & Top 100\% & 23 & 0.9732 & 0.1203 & 42.60 & No \\
Expert & Adaptive Random Forest  & Top 100\% & 23 & 0.9661 & 0.0857 & 27.04 & No \\
Expert & Hoeffding Adaptive Tree  & Top 25\%  & 6  & 0.9245 & 0.0133 & 1.66  & Yes \\
Expert & Hoeffding Tree   & Top 100\% & 23 & 0.8738 & 0.0130 & 5.38  & Yes \\
Expert & Extremely Fast Decision Tree & Top 25\%  & 6  & 0.8280 & 0.0089 & 4.36  & No \\
\hline
LLM & Adaptive Random Forest & Compact     & 8  & 0.9705 & 0.0738 & 8.62 & Yes \\
LLM & Hoeffding Adaptive Tree & Performance & 25 & 0.9435 & 0.0202 & 7.82 & Yes \\
LLM & Hoeffding Tree  & Performance & 25 & 0.9254 & 0.0143 & 5.75 & No \\
\hline
\end{tabular}
\vspace{2pt}
\end{table*}

\subsection{Generalization Evaluation}

To assess the generalizability of the proposed LLM-assisted AutoML framework, an additional experiment is conducted using the CICIDS2017 dataset. The preprocessed dataset, containing 141,537 samples, is obtained from~\cite{10620263}. The original multiclass labels are converted into binary classes (benign and attack). To address class-wise ordering, the dataset is randomly shuffled using a fixed seed of 42. Both workflows use the same shuffled data, with the initial 5\% reserved for model warm-up and, where applicable, feature ranking. The remaining 95\% is evaluated using the prequential test-then-train protocol, where each sample is first predicted and then used to update the model.

The expert-designed workflow evaluates six online model families across four mutual-information-based feature subsets (25\%, 50\%, 75\%, and 100\%), producing 356 candidate configurations. In contrast, the LLM-assisted workflow independently selects three feature subsets and three online model families, resulting in 36 candidate configurations. Both workflows are evaluated using macro-F1, prediction time per sample, and model size. Pareto analysis is used to assess trade-offs between predictive performance and resource efficiency, with Pareto membership determined independently within each workflow's candidate set.

The results in Table~\ref{tab:cicids2017_comparison} compare the best-performing configurations from both workflows. As shown in the table, the LLM-assisted workflow achieves competitive detection performance with a substantially smaller search space. Its best-performing configuration, Adaptive Random Forest, achieves a macro-F1 of 0.9705 using eight features, compared with the highest macro-F1 of 0.9789 achieved by the expert-designed workflow using 23 features. Furthermore, the LLM-assisted Adaptive Random Forest outperforms its expert-designed counterpart in macro-F1 (0.9705 vs. 0.9661), prediction time (0.0738 vs. 0.0857 ms/sample), and model size (8.62 vs. 27.04 MB). These findings are consistent with the pattern observed on ToN-IoT and demonstrate that the LLM-assisted workflow identifies competitive, resource-efficient configurations while evaluating substantially fewer candidates.

\begin{figure}[t]
    \centering
    \includegraphics[width=\linewidth]{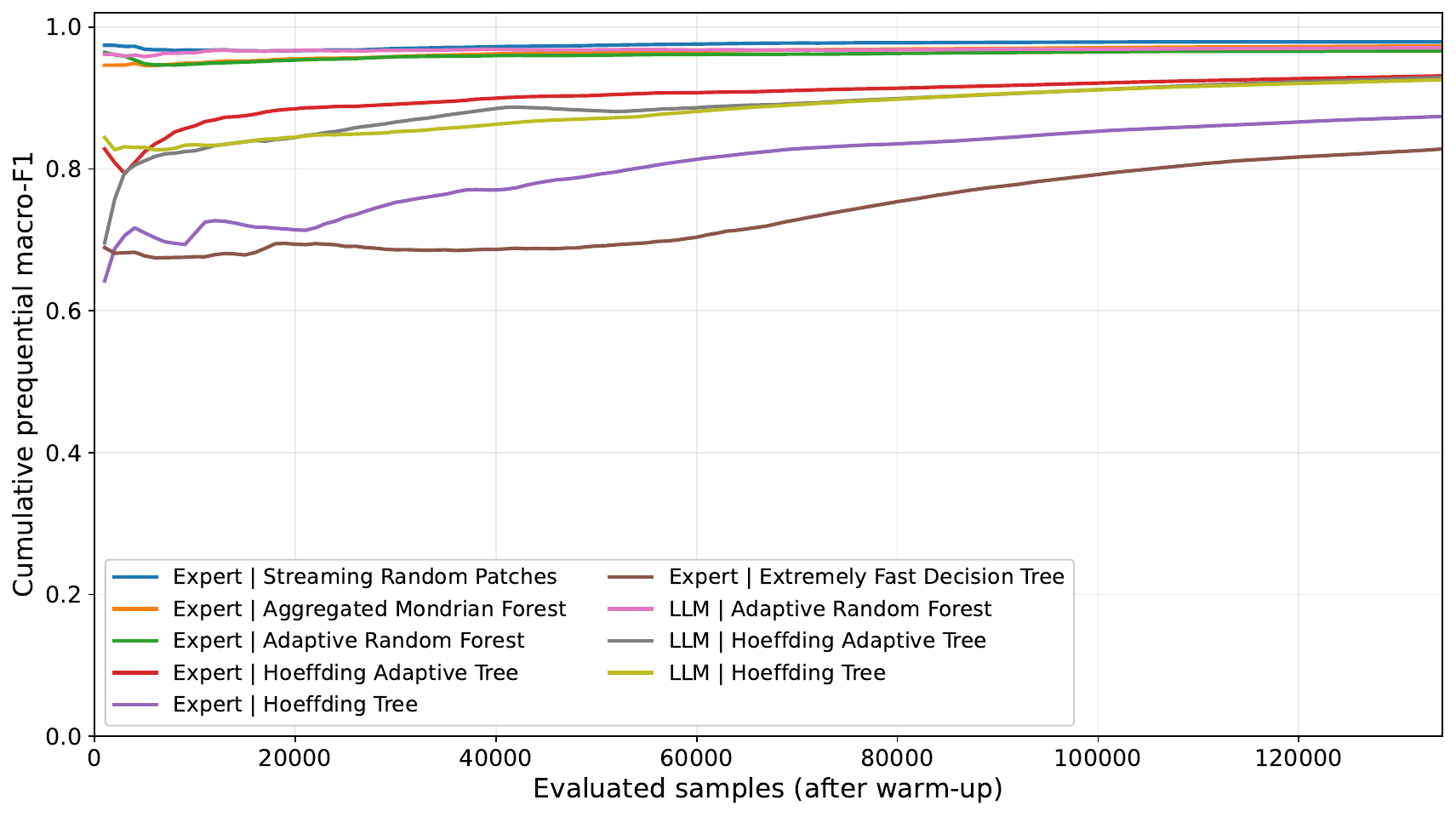}
    \caption{Cumulative prequential macro F1 score versus the number of evaluated traffic samples.}
    \label{fig:learning_curves}
\end{figure}

To further examine online detection performance, Fig.~\ref{fig:learning_curves} presents the cumulative prequential macro-F1 score as a function of the number of processed samples for the best configuration from each model family in both the expert-designed and LLM-assisted workflows on CICIDS2017. The curves illustrate how detection performance evolves as additional traffic samples are processed.

\section{Conclusion}

The central finding of this study is that an LLM can support resource-aware online IoT intrusion detection as a workflow-design assistant. The proposed workflow translated structured dataset information and deployment requirements into three locally validated stages: data and feature engineering, online model selection and hyperparameter optimization, and Pareto-based candidate-configuration evaluation. This design kept raw network traffic and script execution within the local environment while allowing the LLM to support decisions that normally require substantial machine-learning and domain expertise. Candidate configurations were evaluated on temporally ordered traffic using a prequential test-then-train protocol and were selected by jointly maximizing macro F1 score while minimizing runtime per sample and model size.

The experimental results show that the targeted LLM-generated workflow achieved a better overall resource-performance trade-off than the substantially larger expert-designed reference workflow. The best generated configuration, an Adaptive Random Forest using the performance-oriented feature subset, achieved a macro F1 score of 0.9869, a runtime of 0.0835 ms per sample, and a model size of 2.5329 MB. Compared with the strongest expert-designed configuration, it improved detection performance while reducing runtime by approximately 35.7 times and model size by 36.4\%. These results were obtained from 36 candidate experiments, compared with 356 in the expert-designed workflow. The additional evaluation on CICIDS2017 demonstrated a similar trend, with the LLM-assisted workflow achieving competitive detection performance and resource efficiency using a substantially smaller search space, further supporting the generalizability of the proposed approach. The ablation study further showed that the LLM-generated feature subsets made the strongest and most consistent contribution to predictive performance, while the effect of the generated model and hyperparameter search space was more model-dependent.
The repeated-run analysis also showed that the LLM consistently selected the principal feature groups and core online model families, although greater variation occurred in sparse and high-cardinality features and in the exact hyperparameter grids. 
While the proposed LLM-assisted workflow demonstrated competitive performance across both datasets, the extent of these improvements may vary across different experimental settings and deployment environments, which can be further investigated in future work.

\section*{Acknowledgment}

This research was funded in part by the Western Research Chair Program.

\bibliographystyle{IEEEtran}
\bibliography{Ref}

@article{INUWA2024101162,
title = {A comparative analysis of various machine learning methods for anomaly detection in cyber attacks on IoT networks},
journal = {Internet of Things},
volume = {26},
pages = {101162},
year = {2024},
issn = {2542-6605},
doi = {https://doi.org/10.1016/j.iot.2024.101162},
url = {https://www.sciencedirect.com/science/article/pii/S2542660524001033},
author = {Muhammad Muhammad Inuwa and Resul Das}
}

@article{reis2025scalable,
  title={Scalable Intrusion Detection in IoT Networks via Property Testing and Federated Edge AI},
  author={Reis, Manuel JCS},
  journal={IEEE Access},
  year={2025},
  publisher={IEEE}
}

@article{wahab2022intrusion,
  title={Intrusion detection in the iot under data and concept drifts: Online deep learning approach},
  author={Wahab, Omar Abdel},
  journal={IEEE Internet of Things Journal},
  volume={9},
  number={20},
  pages={19706--19716},
  year={2022},
  publisher={IEEE}
}

@article{yang2025toward,
  title={Toward Autonomous and Efficient Cybersecurity: A Multi-Objective AutoML-Based Intrusion Detection System},
  author={Yang, Li and Shami, Abdallah},
  journal={IEEE Transactions on Machine Learning in Communications and Networking},
  volume={3},
  pages={1244--1264},
  year={2025},
  publisher={IEEE}
}

@article{gu2025large,
  title={Large language models for constructing and optimizing machine learning workflows: A survey},
  author={Gu, Yang and You, Hengyu and Cao, Jian and Yu, Muran and Fan, Haoran and Qian, Shiyou},
  journal={ACM Transactions on Software Engineering and Methodology},
  year={2025},
  publisher={ACM New York, NY}
}

@article{huang2025human,
  title={A human-centered automated machine learning agent with large language models for multimodal data management and analysis},
  author={Huang, Rong and Tao, Su},
  journal={Frontiers in Artificial Intelligence},
  volume={8},
  pages={1680845},
  year={2025},
  publisher={Frontiers Media SA}
}

@inproceedings{trirat2025automl,
  title={AutoML-Agent: A Multi-Agent LLM Framework for Full-Pipeline AutoML},
  author={Trirat, Patara and Jeong, Wonyong and Hwang, Sung Ju},
  booktitle={Proceedings of the 42nd International Conference on Machine Learning},
  series={Proceedings of Machine Learning Research},
  volume={267},
  year={2025}
}

@misc{toniot_dataset,
  author       = {{UNSW Research}},
  title        = {The {TON\_IoT} Datasets},
  year         = {2021},
  url          = {https://research.unsw.edu.au/projects/toniot-datasets},
  note         = {Accessed: 2026-03-22}
}

@article{montiel2021river,
  title={River: machine learning for streaming data in python},
  author={Montiel, Jacob and Halford, Max and Mastelini, Saulo Martiello and Bolmier, Geoffrey and Sourty, Raphael and Vaysse, Robin and Zouitine, Adil and Gomes, Heitor Murilo and Read, Jesse and Abdessalem, Talel and others},
  journal={Journal of Machine Learning Research},
  volume={22},
  number={110},
  pages={1--8},
  year={2021}
}

@article{nakip2024online,
  title={Online self-supervised deep learning for intrusion detection systems},
  author={Nak{\i}p, Mert and Gelenbe, Erol},
  journal={IEEE transactions on information forensics and security},
  volume={19},
  pages={5668--5683},
  year={2024},
  publisher={IEEE}
}

@unpublished{dehrouyeh2026resource,
  author = {Dehrouyeh, Fatemeh and Yang, Li and Shami, Abdallah},
  title = {Resource-Aware Online Intrusion Detection for IoT Using Multi-Objective AutoML},
  note = {Submitted to IEEE Internet of Things Journal},
  year = {2026}
}

@article{agbedanu2025almanet,
  title={ALMANET: A hybrid online learning IDS for real-time IoT security},
  author={Agbedanu, Promise Ricardo and Yang, Shanchieh Jay and Musabe, Richard and Gatare, Ignace and Rwigema, James},
  journal={Egyptian Informatics Journal},
  volume={31},
  pages={100764},
  year={2025},
  publisher={Elsevier}
}

@article{shahraki2022comparative,
  title={A comparative study on online machine learning techniques for network traffic streams analysis},
  author={Shahraki, Amin and Abbasi, Mahmoud and Taherkordi, Amir and Jurcut, Anca Delia},
  journal={Computer Networks},
  volume={207},
  pages={108836},
  year={2022},
  publisher={Elsevier}
}

@article{abdulboriy2024incremental,
  title={An incremental majority voting approach for intrusion detection system based on machine learning},
  author={Abdulboriy, Alimov and Shin, Ji Sun},
  journal={IEEE Access},
  volume={12},
  pages={18972--18986},
  year={2024},
  publisher={IEEE}
}

@article{pederzoli2025noctowl,
  title={NOCTOWL: Adaptive Tree-Based Model for Network Anomaly Detection Under Delayed and Sampled Label Availability},
  author={Pederzoli, Sara and Paganelli, Matteo and Contalbo, Michele Luca and Benassi, Riccardo and Tiano, Donato and Iannucci, Stefano and Guerra, Francesco},
  journal={IEEE Access},
  volume={13},
  pages={197899--197911},
  year={2025},
  publisher={IEEE}
}

@article{gomes2017adaptive,
  title={Adaptive random forests for evolving data stream classification},
  author={Gomes, Heitor M and Bifet, Albert and Read, Jesse and Barddal, Jean Paul and Enembreck, Fabr{\'\i}cio and Pfharinger, Bernhard and Holmes, Geoff and Abdessalem, Talel},
  journal={Machine Learning},
  volume={106},
  number={9},
  pages={1469--1495},
  year={2017},
  publisher={Springer}
}

@inproceedings{manapragada2022extremely,
  title={Extremely fast hoeffding adaptive tree},
  author={Manapragada, Chaitanya and Salehi, Mahsa and Webb, Geoffrey I},
  booktitle={2022 IEEE International Conference on Data Mining (ICDM)},
  pages={319--328},
  year={2022},
  organization={IEEE}
}

@article{esteban2024hoeffding,
  title={Hoeffding adaptive trees for multi-label classification on data streams},
  author={Esteban, Aurora and Cano, Alberto and Zafra, Amelia and Ventura, Sebasti{\'a}n},
  journal={Knowledge-Based Systems},
  volume={304},
  pages={112561},
  year={2024},
  publisher={Elsevier}
}

@article{abdullahi2025systematic,
  title={A Systematic Literature Review of Concept Drift Mitigation in Time-Series Applications},
  author={Abdullahi, Mujaheed and Alhussian, Hitham and Aziz, Norshakirah and Abdulkadir, Said Jadid and Baashar, Yahia and Alashhab, Abdussalam Ahmed and Afrin, Afroza},
  journal={IEEE Access},
  year={2025},
  publisher={IEEE}
}

@article{gerasimou2024characterization,
  title={Characterization of the Jaccard dissimilarity metric and a generalization},
  author={Gerasimou, Georgios},
  journal={Discrete Applied Mathematics},
  volume={355},
  pages={57--61},
  year={2024},
  publisher={Elsevier}
}

@article{gupta2023chatgpt,
  title={From chatgpt to threatgpt: Impact of generative ai in cybersecurity and privacy},
  author={Gupta, Maanak and Akiri, CharanKumar and Aryal, Kshitiz and Parker, Eli and Praharaj, Lopamudra},
  journal={IEEE access},
  volume={11},
  pages={80218--80245},
  year={2023},
  publisher={IEEE}
}

@article{li2023multi,
  title={Multi-objective archiving},
  author={Li, Miqing and L{\'o}pez-Ib{\'a}{\~n}ez, Manuel and Yao, Xin},
  journal={IEEE Transactions on Evolutionary Computation},
  volume={28},
  number={3},
  pages={696--717},
  year={2023},
  publisher={IEEE}
}

@inproceedings{domingos2000mining,
  title={Mining high-speed data streams},
  author={Domingos, Pedro and Hulten, Geoff},
  booktitle={Proceedings of the sixth ACM SIGKDD international conference on Knowledge discovery and data mining},
  pages={71--80},
  year={2000}
}

@inproceedings{bifet2009adaptive,
  title={Adaptive learning from evolving data streams},
  author={Bifet, Albert and Gavalda, Ricard},
  booktitle={International symposium on intelligent data analysis},
  pages={249--260},
  year={2009},
  organization={Springer}
}

@inproceedings{gomes2019streaming,
  title={Streaming random patches for evolving data stream classification},
  author={Gomes, Heitor Murilo and Read, Jesse and Bifet, Albert},
  booktitle={2019 IEEE international conference on data mining (ICDM)},
  pages={240--249},
  year={2019},
  organization={IEEE}
}

@inproceedings{manapragada2018extremely,
  title={Extremely fast decision tree},
  author={Manapragada, Chaitanya and Webb, Geoffrey I and Salehi, Mahsa},
  booktitle={Proceedings of the 24th ACM SIGKDD international conference on knowledge discovery \& data mining},
  pages={1953--1962},
  year={2018}
}

@article{mourtada2021amf,
  title={AMF: Aggregated Mondrian forests for online learning},
  author={Mourtada, Jaouad and Ga{\"\i}ffas, St{\'e}phane and Scornet, Erwan},
  journal={Journal of the Royal Statistical Society Series B: Statistical Methodology},
  volume={83},
  number={3},
  pages={505--533},
  year={2021},
  publisher={Oxford University Press}
}

@article{celik2023online,
  title={Online automl: An adaptive automl framework for online learning},
  author={Celik, Bilge and Singh, Prabhant and Vanschoren, Joaquin},
  journal={Machine Learning},
  volume={112},
  number={6},
  pages={1897--1921},
  year={2023},
  publisher={Springer}
}

@article{neutatz2024automl,
  title={AutoML in heavily constrained applications},
  author={Neutatz, Felix and Lindauer, Marius and Abedjan, Ziawasch},
  journal={The VLDB Journal},
  volume={33},
  number={4},
  pages={957--979},
  year={2024},
  publisher={Springer}
}

@article{kipruto2026scalable,
  title={Scalable Hybrid Online Machine Learning for Real-Time Intrusion Detection in Electric Vehicle Charging Systems},
  author={Kipruto, Josiah and Pranggono, Bernardi and Shukla, Raj},
  journal={IEEE Access},
  year={2026},
  publisher={IEEE}
}

@article{ALENCAR2026106325,
title = {Concept drift detection in delayed and partially labeled data streams: An experimental survey},
journal = {Digital Signal Processing},
volume = {182},
pages = {106325},
year = {2026},
issn = {1051-2004},
doi = {https://doi.org/10.1016/j.dsp.2026.106325},
url = {https://www.sciencedirect.com/science/article/pii/S1051200426004434},
author = {Brenno Alencar and Guilherme Cassales and Heitor Murilo Gomes and Cássio Prazeres and Tatiane Rios and Albert Bifet and Ricardo Rios}
}

@misc{anthropic_pricing_2026,
  author       = {{Anthropic}},
  title        = {Pricing},
  howpublished = {Claude Platform Documentation},
  url          = {https://platform.claude.com/docs/en/about-claude/pricing#frequently-asked-questions},
  note         = {Accessed: October 8, 2026}
}

@article{KHEDDAR2025103347,
title = {Transformers and large language models for efficient intrusion detection systems: A comprehensive survey},
journal = {Information Fusion},
volume = {124},
pages = {103347},
year = {2025},
issn = {1566-2535},
doi = {https://doi.org/10.1016/j.inffus.2025.103347},
url = {https://www.sciencedirect.com/science/article/pii/S1566253525004208},
author = {Hamza Kheddar}
}

@article{mehavilla2026evaluating,
  title={Evaluating large language models effectiveness for flow-based intrusion detection: a comparative study with ML and DL baselines},
  author={Mehavilla, Lorena and Rodr{\'\i}guez, Mar{\'\i}a and Garc{\'\i}a, Jos{\'e} and Alesanco, {\'A}lvaro},
  journal={Artificial Intelligence Review},
  volume={59},
  number={2},
  pages={50},
  year={2026},
  publisher={Springer}
}

@ARTICLE{10620263,
  author={Dehrouyeh, Fatemeh and Yang, Li and Badrkhani Ajaei, Firouz and Shami, Abdallah},
  journal={IEEE Access}, 
  title={On TinyML and Cybersecurity: Electric Vehicle Charging Infrastructure Use Case}, 
  year={2024},
  volume={12},
  number={},
  pages={108703-108730},
  doi={10.1109/ACCESS.2024.3437192}}

@article{almufarreh2026enhancing,
  title={Enhancing cybersecurity with Explainable Artificial Intelligence: technical framework and applications in training labs},
  author={Almufarreh, Ahmad and Ahmad, Ashfaq and Arshad, Muhammad and Onn, Choo Wou and Kiplangat, Yegon Michael},
  journal={Frontiers in Computer Science},
  volume={8},
  pages={1863891},
  year={2026},
  publisher={Frontiers Media SA}
}

@inproceedings{yang2026multi,
  author    = {Li Yang},
  title     = {A Multi-Objective AutoML-based Efficient Intrusion Detection System for EV Charging Networks},
  booktitle = {Proc. IEEE Global Communications Conference (GLOBECOM)},
  year      = {2026},
  note      = {To appear},
  doi       = {10.48550/arXiv.2608.02274},
  url       = {https://arxiv.org/abs/2608.02274}
}

@article{noh2025adaptive,
  title={Adaptive resource allocation optimization using large language models in dynamic wireless environments},
  author={Noh, Hyeonho and Shim, Byonghyo and Yang, Hyun Jong},
  journal={IEEE Transactions on Vehicular Technology},
  volume={74},
  number={10},
  pages={16630--16635},
  year={2025},
  publisher={IEEE}
}

@article{lira2024large,
  title={Large language models for zero touch network configuration management},
  author={Lira, Oscar G and Caicedo, Oscar M and da Fonseca, Nelson LS},
  journal={IEEE Communications Magazine},
  volume={63},
  number={7},
  pages={146--153},
  year={2024},
  publisher={IEEE}
}

\end{document}